# Giant zero-field spin splitting and parallel-field magnetoresistance in (001)- and (111)-oriented $Al_2O_3/SrTiO_3$ heterostructures with high electron concentration

Zhu Qin,[1,*] Ding Bang Zhou[1,2,*] Yang Yang,[1] Liefeng Feng,[1] and Kuang Hong Gao[1,†]

[1]*Tianjin Key Laboratory of Low Dimensional Materials Physics and Preparing Technology, Department of Physics, Tianjin University, Tianjin 300354, China*

[2]*Analysis and Testing Center of Tianjin University, Tianjin 300072, China*

We investigate the magnetotransport properties of (001)- and (111)-oriented $Al_2O_3/SrTiO_3$ heterostructures with high electron concentration. Weak-antilocalization analysis yields a giant zero-field spin splitting of ~26 meV at low temperatures, significantly larger than the reported values in $SrTiO_3$-based heterostructures. This enhancement is attributed to the combination of high electron concentration and a relatively large spin-orbit field. At low temperatures, the out-of-plane anisotropic magnetoresistance (AMR) reaches 130%, accompanied by a pronounced parallel-field magnetoresistance (MR). The parallel-field MR can be attributed to the interlayer phase-coherent transport. The interlayer transport analysis yields an interlayer-spacing lower bound of 18.5–48.9 nm, much larger than the $TiO_2$ interlayer distance, indicating that several adjacent conducting layers can be equivalently treated as two layers with a larger separation. The planar Hall effect is attributed to the anisotropic orbital MR rather than the chiral anomaly. The in-plane AMR shows the two-fold symmetry in the (001) sample while the four-fold symmetry emerges at high fields in the (111) sample. These results deepen the understanding of spin-orbit coupling and parallel-field magnetotransport in $SrTiO_3$-based heterostructures.

[*]These authors contribute equally to this work.

[†]Corresponding author: khgao@tju.edu.cn

# I. INTRODUCTION

Two-dimensional electron gas confined in $SrTiO_3$-based heterostructures provides a fertile platform to study some unique phenomena such as interfacial ferromagnetism, two-dimensional superconductivity, high-mobility electrical transport, and tunable spin-orbit coupling [1-4]. The tunable spin-orbit coupling can be used to control spin transport in spintronic devices [5], which causes the zero-field spin splitting that can be quantified by applying the spin-orbit splitting energy $\Delta_{so}$. The $\Delta_{so}$ of at least 26 meV is indispensable to realize spintronic device that works at room temperature. Unfortunately, the reported $\Delta_{so}$ value is typically below ~10 meV in $SrTiO_3$-based heterostructures [6-9], which makes it an urgent task to enhance this spin splitting. Among all $SrTiO_3$-based heterostructures, the most extensively studied is the $LaAlO_3/SrTiO_3$ heterostructures with $SrTiO_3$ in the (001) crystallographic orientation. Along this crystallographic direction, as seen in Fig. 1, the structure of $SrTiO_3$ comprises alternating stacking of $TiO_2$ and SrO layers, with the former mainly contributing to the carrier transport [10]. The unique layered structure is remarkably different from conventional heterostructures such as AlGaAs/GaAs and InAlAs/InGaAs [11]. This is expected to give rise to some special transport phenomena that have not been found before despite more than two decades of research [12].

In contrast to the (001) orientation, the (111) orientation consists of alternating Ti and $SrO_3$ layers, with a graphene-like lattice of the crystallographic plane. Based on this graphene-like crystal structure, the exotic topological state was predicted theoretically in the (111)-oriented $LaAlO_3/SrTiO_3$ heterostructures [13,14]. Since then, there have been a series of experimental reports about the (111) interface. Rout *et al*. found a nontrivial link between the spin-orbit interaction and superconductivity that is not reported in the (001) interface [15]. Khanna *et al*. reported that the transport property of the (111) interface is dominated by symmetry-induced curved Fermi contours, whereas the (001) interface is dominated by correlation-induced population transfer [16]. A six-fold in-plane anisotropic magnetoresistance (AMR) is observed in the (111) interface [17] while only four-fold in-plane AMR emerges in the (001) interface [18].

Focusing on the in-plane AMR theoretically, Boudjada *et al*. show that the AMR of the (111) interface is governed by hybridized outer bands, whereas that of the (001) interface is dominated by a pair of bands [19]. He *et al*. observed an out-of-plane spin texture in a two-dimensional electron gas confined in (111)-oriented $SrTiO_3$ [20] in contrast to the in-plane spin texture in the (001) interface. These reports point to orientation-dependent transport in $SrTiO_3$-based heterostructures. However, most studies have focused on one crystallographic orientation at a time, and a direct comparison between (001)- and (111)-oriented heterostructures grown under identical conditions remains scarce. Moreover, as noted above, the reported $\Delta_{so}$ values in $SrTiO_3$-based heterostructures have generally remained below ~10 meV, leaving considerable room for enhancement. These considerations motivate the present comparative study.

In this work, the magnetotransport properties of both (001)- and (111)-oriented $Al_2O_3/SrTiO_3$ heterostructures are studied. Through analyzing the weak antilocalization effect, we obtain a giant zero-field spin splitting of ~26 meV for both samples. Remarkably, we observed a large out-of-plane AMR, and its maximum reaches to 130% at low temperatures. Accompanied with the large out-of-plane AMR, there appears a strong parallel-field magnetoresistance (MR) that can be well explained by the existing theory of the parallel-field magnetotransport. Meanwhile, there emerges a two-fold planar Hall effect in both samples that arises from the anisotropic orbital MR.

## II. EXPERIMENTAL METHOD

$Al_2O_3$ layer is deposited by magnetron sputtering with a polycrystalline $Al_2O_3$ target (99.99%) on (001)- and (111)-oriented $SrTiO_3$ single crystals to form $Al_2O_3/SrTiO_3$ heterostructures. To remove Sr-related oxides on the surface, $SrTiO_3$ single crystals were firstly immersed in 120 $^{o}C$ de-ionized water for one hour, and then were transferred into an acid solution for another one hour. Finally, they were annealed at 980 $^{o}C$ in oxygen atmosphere for three hours. Two pieces of single crystals [one is in the (001) orientation and the other is in the (111) orientation] were put into the sputtering chamber simultaneously. After pre-sputtering for 20 min, sputtering was started at a power of 80 W and continued for one hour. During sputtering, the substrate temperature was kept at 670 $^{\circ}$C by using a heater installed on the back of sample holder. The high substrate temperature is expected to introduce more oxygen vacancies that can cause high electron concentration [21,22]. Hall-bar samples were obtained by using a shadow mask. For convenience, the two samples, $Al_2O_3/SrTiO_3(001)$ and $Al_2O_3/SrTiO_3(111)$, are referred to as S001 and S111, respectively. For the measurement of transport properties, Al film was thermally evaporated to form Ohmic contacts. Magnetotransport and Hall-effect measurements were conducted in a physical property measurement system (Quantum Design). During measurements, the sample holder was fixed on a copper rotator to continuously alter angle between current and magnetic field. The longitudinal and transverse voltages were recorded simultaneously, and longitudinal and Hall data were symmetrized and antisymmetrized with respect to the magnetic field to eliminate possible mixing between the longitudinal and Hall resistance signals.

# III. RESULTS AND DISCUSSION

## A. Spin-orbit coupling

Figures 2(a) and 2(b) show the sheet resistance $R_s$ as a function of temperature for both samples. $R_s$ shows a typical metallic characteristic for each sample: as temperature decreases from 300 K, it decreases monotonously down to ~50 K below which a saturating trend appears. The residual resistivity ratio RRR is defined as $R_s(300\text{ K})/R_s(2\text{ K})$ that is calculated to be 1868 and 2526 for S001 and S111, respectively. The larger RRR is suggestive of the lower disorder in S111, which will be discussed later. Figures 2(c) and 2(d) show MR curves with magnetic field parallel to the normal of the sample plane at various temperatures for both samples, respectively. Here, MR is defined as $\text{MR} = [R_s(B) - R_s(B = 0\text{ T})]/R_s(B = 0\text{ T}) \times 100\%$. A very large positive MR is observed and the maximum reaches 613% and 946% at 2 K and 9 T for S001 and S111, respectively. In the low field range of 0 – ~2 T, MR is likely dominated by the weak antilocalization (WAL) effect because of the strong spin-orbit coupling. Meanwhile, a linear field dependence is observed in the high field and no saturating trend emerges up to 9 T, although the magnitude of the linear MR is gradually diminished with increasing temperature. The observed linear MR can be attributed to the classical disorder mechanism [23,24], in which the unsaturated MR shows a quadratic (linear) field dependence at low (high) fields [25]. It is well known that the MR with two components (i.e., quadratic MR at low fields and linear MR at high fields) can be well described by an empirical formula $\mathrm{MR} = (k^2 B^2 + a^2)^{0.5} - a$ ($k$ and $a$ are two constants) [26,27]. Indeed, as seen in Fig. 2(e) for S001 at 10 K as an example, the fitting curve follows the experimental data closely at high fields, but with a slight deviation at low fields [see Fig. 2(f)]. This deviation can be reasonably attributed to the presence of the WAL effect.

In order to study the WAL-caused MR, we subtracted the disorder-induced MR from the experimental data (see section 1 in supplementary material). Then, the quantum conductivity $\Delta\sigma$ was calculated by using relation $\Delta\sigma = 1/R_{\mathrm{s}}(B) - 1/R_{\mathrm{s}}(B = 0\ \mathrm{T})$. As seen in Figs. 3(a) and 3(b) respectively for S001 and S111, the WAL peak is well developed near zero field at any given temperature, which is progressively suppressed as temperature increases. The magnetic field $B_{\mathrm{min}}$ at which $\Delta\sigma$ shows a minimum is almost temperature independent from 2 K up to 15 K (see dashed lines). This indicates that the spin-orbit coupling field $B_{\mathrm{so}}$ is also temperature independent in this temperature region because $B_{\mathrm{so}} \approx B_{\mathrm{min}} / 4$ [28]. For both samples, the $|B_{\mathrm{min}}|$ is equal to ~1.7 T that is comparable to the reported values in $SrTiO_3$-based heterostructures [8,29-31] but far larger than that in conventional two-dimensional systems such as InAlAs/InGaAs and AlGaN/GaN heterostructures [32-34]. This is indicative of the more strong spin-orbit coupling in $SrTiO_3$-based heterostructures. Above 15 K, however, an enhancement of the spin-orbit coupling field is observed (see arrows), which will be discussed later. Because of the layered structure, the transport property of the studied samples should be two-dimensional electronically and the three-dimensional WAL theory cannot be used to describe the experimental data (section 1 in supplementary material).

Regarding the two-dimensional WAL theory, there are two widely-used models: the Iordanskii-Lyanda-Geller-Pikus (ILP) model and the Hikami-Larkin-Nagaoka (HLN) model [35,36]. The former incorporates both $k_F$-linear and $k_F$-cubic terms ($k_F$ is the Fermi wave vector), and the $k_F$-linear term is negligible in $SrTiO_3$-based two-dimensional systems [29,37]. In this case, the ILP model is equivalent to the HLN model in which $\Delta\sigma$ is given by

$$
\begin{aligned}
\Delta\sigma_{\mathrm{HLN}} = G_0 \Bigg[ & \Psi\left(\frac{1}{2}+\frac{B_\varphi + B_{\mathrm{so}}}{B}\right) + \frac{1}{2}\Psi\left(\frac{1}{2}+\frac{B_\varphi + 2B_{\mathrm{so}}}{B}\right) - \frac{1}{2}\Psi\left(\frac{1}{2}+\frac{B_\varphi}{B}\right) \\
& - \ln\left(\frac{B_\varphi + B_{\mathrm{so}}}{B}\right) - \frac{1}{2}\ln\left(\frac{B_\varphi + 2B_{\mathrm{so}}}{B}\right) + \frac{1}{2}\ln\left(\frac{B_\varphi}{B}\right) \Bigg],
\end{aligned} \tag{1}
$$

where $G_0 = e^2/(2\pi^2\hbar)$, $\hbar$ is the reduced Planck’s constant, $\Psi(x)$ is the digamma function, $B_\varphi = \hbar/(4eL_\varphi^2)$, $L_\varphi$ is the phase coherence length, $B_{\mathrm{so}} = \hbar/(4eL_{\mathrm{so}}^2)$, and $L_{\mathrm{so}}$ is the spin-orbit scattering length. Unfortunately, we find that the experimental data cannot be reproduced by using Eq. (1). By observation, one can see a very large $\Delta\sigma$ value of $\sim 10^5$ $G_0$ at low temperature in our samples, which is likely a main reason. Indeed, we note that there is a small $\Delta\sigma$ value of several $G_0$ for the reported results where Eq. (1) can apply successfully [29,38-40]. These large $\Delta\sigma$ are comparable to the reported values in several layered materials [41,42] where a simplified HLN formula with a strong spin-orbit coupling limit (i.e., $B_{\mathrm{min}}$ is infinitely large) is used: $\Delta\sigma = \alpha G_0[\ln(B_\varphi/B) - \Psi(0.5 + B_\varphi/B)]$. In this formula, the parameter $\alpha$ is often interpreted as an effective number of transport channels, and this interpretation is model-dependent [43]. For our samples, $|B_{\mathrm{min}}| < 2\ \mathrm{T}$. Namely, $B_{\mathrm{min}}$ is a finite value. We therefore introduce this parameter into Eq. (1), yielding a new equation $\Delta\sigma = \alpha\Delta\sigma_{\mathrm{HLN}}$. As seen in Figs. 3(a) and 3(b) respectively for S001 and S111, the experimental data can be well reproduced by using this equation (red solid lines are fitting curves). During the fitting process, we treated $\alpha$, $L_\varphi$, and $L_{\mathrm{so}}$ as three fitting parameters.

The extracted $L_\varphi$, as seen in Figs. 3(c) and 3(d) respectively for S001 and S111 (open squares), is almost temperature independent in the low temperature range of 2-10 K, which can be attributed to the presence of the saturation term [44]. Above 10 K, the extracted $L_\varphi$ demonstrates a decreasing trend with increasing temperature for each sample. Regarding the electron dephasing in two-dimensional system, the electron-electron scattering is expected to be the dominant mechanism at low temperatures. According to the Fermi liquid theory [45], the electron-electron scattering rate $\tau_{ee}^{-1}$ is proportional to temperature $T$ for $k_{\mathrm{B}}T\tau_{\mathrm{tr}}/\hbar < 1$ and is proportional to $T^2 \ln T$ for $k_{\mathrm{B}}T\tau_{\mathrm{tr}}/\hbar > 1$, where $k_{\mathrm{B}}$ is the Boltzmann constant and $\tau_{tr}$ is the momentum relaxation time. In light of Hall analysis shown later, $\tau_{tr}$ is calculated and consequently the value for $k_{\mathrm{B}}T\tau_{\mathrm{tr}}/\hbar$ is obtained, which varies between 5 and 24 in the temperature range of 2-30 K for both samples. Namely, the condition $k_{\mathrm{B}}T\tau_{\mathrm{tr}}/\hbar > 1$ is satisfied. Considering the expression $L_{\varphi} = (D\tau_{ee})^{0.5}$ ($D$ is the diffusion constant), one can obtain an approximate relation $L_{\varphi} \propto 1/T(\ln T)^{0.5}$. As seen in Figs. 3(c) and 3(d) respectively for S001 and S111, $L_{\varphi}$ vs $T$ plots can be reproduced by this relation (solid lines are fits). That is, the decrease in $L_{\varphi}$ at high temperatures can be attributed to the electron-electron scattering.

The extracted $L_{\mathrm{so}}$, as seen in Figs. 3(c) and 3(d) respectively for S001 and S111 (open circles), is temperature independent (~20 nm for both samples) in the low temperature range of 2-15 K. And a slight decrease appears above 15 K for both samples. Since $L_{\mathrm{so}}$ is directly related to the strength of the spin-orbit coupling, it is expected that there is no significant difference in $\Delta_{\mathrm{so}}$ between these two samples. By using the extracted $L_{\mathrm{so}}$, we calculated $B_{\mathrm{so}}$ according to the relation $B_{\mathrm{so}} = \hbar/(4eL_{\mathrm{so}}^{2})$. As shown in Fig. 4(e), the calculated $B_{\mathrm{so}}$ is indeed equal to $\sim B_{\mathrm{min}}/4$ for S111 [28]. The extracted $\alpha$, as seen in Figs. 3(c) and 3(d) respectively for S001 and S111 (filled squares), is notably large (i.e, $10^5$-$10^6$) and monotonously decreases with increasing temperature. Although the specific origin of this enhancement remains unclear, similar large $\alpha$ values have also been reported in some layered materials and Heusler compounds [42,46,47], suggesting that the present fitting may reflect a comparable underlying mechanism. Further investigation is needed to clarify the physical reason for this behavior.

To obtain $\Delta_{\mathrm{so}}$, we further analyze the Hall data. As shown in Fig. 4(a) for S001, the slope of the Hall resistance $R_{xy}$ vs $B$ curve is negative in the studied temperature range, indicating that transport carriers are electrons. Importantly, these curves are nonlinear in the temperature range of 2-100 K, implying that there coexist multiple electrons in different bands. But above 100 K, a linear field dependence emerges, presumably due to the enhanced inter-band scattering. For S111, as seen in Fig. 4(b), nearly the same data is obtained. For the nonlinear $R_{xy}$ vs $B$ curves, we use the two-band model to fit the experimental data [48],

$$R_{xy} = -\frac{1}{e} \frac{\left(\frac{n_1\mu_1^2}{1+\mu_1^2B^2} + \frac{n_2\mu_2^2}{1+\mu_2^2B^2}\right)B}{\left(\frac{n_1\mu_1}{1+\mu_1^2B^2} + \frac{n_2\mu_2}{1+\mu_2^2B^2}\right)^2 + \left(\frac{n_1\mu_1^2}{1+\mu_1^2B^2} + \frac{n_2\mu_2^2}{1+\mu_2^2B^2}\right)^2 B^2} \tag{2}$$

with a constraint of $R_{\mathrm{s}}(B = 0\,\mathrm{T}) = (n_1e\mu_1 + n_2e\mu_2)^{-1}$, where $n_1$ ($\mu_1$) and $n_2$ ($\mu_2$) are respectively electron concentrations (mobilities) for each band. As seen in Figs. 4(a) and 4(b) respectively for S001 and S111, the fitting curves follow the experimental curves very closely (solid lines in the field range of -9 – 0 T are fits).

The fit-obtained parameters for S001 are shown in Fig. 4(c), and Hall concentration $n_{\mathrm{H}}$ obtained from linearly fitting the $R_{xy}$ vs $B$ curve above 100 K is also given for comparison. We found that the fit-obtained value for $n_1 + n_2$ varies between $4.7 - 5.4 \times 10^{15}$ $cm^{-2}$ that is comparable to $n_{\mathrm{H}}$ ($6.7 - 7.2 \times 10^{15}$ $cm^{-2}$) at high temperatures, indicating the validity of the two-band fitting. Considering that the interface between $Al_2O_3$ and $SrTiO_3$ layers can confine electrons with concentration in the order of $10^{14}$-$10^{15}$ $cm^{-2}$ [49], it is reasonable to deduce that some electrons overflow from the interface and enter into $SrTiO_3$ bulk. Namely, there are two transport channels for electrons: one confined near the interface and the other diffused within $SrTiO_3$ substrate. A similar situation must occur in S111 because both $n_1$ and $n_2$ [Fig. 4(d)] are nearly equivalent to those in S001. Both fit-obtained $\mu_1$ and $\mu_2$ decrease on increasing temperature from 2 K up to 50 K above which a saturated trend is observed for both samples. However, the decrease in $\mu_2$ is relatively slow compared with that in $\mu_1$. We think that the fit-obtained $n_1$ and $\mu_1$ are respectively electron concentration and mobility for the interfacial channel while $n_2$ and $\mu_2$ are corresponding parameters for the bulk channel. This is because the $\mu_1$ value at low temperatures for both samples is comparable to the reported values in $Al_2O_3/SrTiO_3$ heterostructures [49,50] and far higher than that in bulk $SrTiO_3$ [51,52]. It should be mentioned that the maximum $\mu_2$ of $\sim 8 \times 10^4$ $cm^2V^{-1}s^{-1}$ in S111 is larger than that of $\sim 5 \times 10^4$ $cm^2V^{-1}s^{-1}$ in S001. This, together with the larger RRR mentioned above, is indicative of the lower disorder in S111 compared with S001. This is very likely because the interfacial channel of sample S111 is located far from the interface containing more defects such as oxygen vacancies [53]. Since the WAL effect mainly arises from the interfacial channel, the fit-obtained $\mu_1$ can be used to calculate $\tau_{tr}$ by using the relation $\tau_{tr} = e\mu_1 / m^*$ (here effective mass $m^* = 1.2m_0$) for the coherence scattering [50]. As a result, the aforementioned value for $k_B T \tau_{tr} / \hbar$ can be obtained.

For $k_F$-cubic Rashba spin-orbit interaction like $SrTiO_3$-based heterostructures, $\Delta_{so}$ is given by the relation $\Delta_{so} = \hbar\Omega_3$ where $\Omega_3$ is the $k_F$-cubic Rashba term that can be obtained by $\Omega_3 = 1/(2\tau_{so}\tau_{tr})^{0.5}$ [4,29,30]. In light of the relations $L_{so} = (D\tau_{so})^{0.5}$, $D = V_F^2 \tau_{tr} / 2$, $V_F = \hbar k_F / m^*$, and $k_F = (2\pi n_1)^{0.5}$, one can obtain

$$\Delta_{so} = \hbar^2 \sqrt{\pi n_1 / 2} / (m^* L_{so}). \tag{3}$$

According to this equation, we calculated $\Delta_{so}$ by using the fit-obtained $L_{so}$. The calculated $\Delta_{so}$ as a function of temperature is shown in Fig. 4(f) for both samples. There are three characteristics in these data to note. First, there is no significant difference in the magnitude of $\Delta_{so}$ between two samples. This indicates that the graphene-like crystallographic plane in S111 has no significant impact on the strength of the spin-orbit coupling. Second, $\Delta_{so}$ is temperature independent in the temperature range of 2-15 K, in agreement with the conventional $k \cdot p$ theory [54]. Above 15 K, it demonstrates an increase with temperature, consistent with the aforementioned observation that $B_{so}$ is enhanced at high temperatures [see Figs. 3(a) and 3(b) respectively for S001 and S111]. The origin of the increase may be related to the temperature dependence of the Laude *g* factor or the electron mobility [55,56], which needs further study. Third, as shown in Fig. 5, the $\Delta_{so}$ values (near 26 meV) at low temperatures are much larger than those reported in $SrTiO_3$-based heterostructures [7-9,23,29,57-69], offering a possible route for room-temperature spintronic device applications.

For the large $\Delta_{so}$, there are two possible reasons according to Eq. (3): a high carrier concentration $n_1$ and a small $L_{so}$ (corresponding to a large $B_{so}$). The $B_{so}$ value, as mentioned above [Fig. 4(e)], is far larger than that in conventional two-dimensional system. Notably, the $L_{so}$ value in $SrTiO_3$-based transport systems is reported to vary between ~10 and ~100 nm [7-9,23,29,57-69]. Assuming that $L_{so}$ is $n_1$ independent, $\Delta_{so}$ was calculated by substituting $L_{so} = 10$ nm and 100 nm into Eq. (3). As seen in Fig. 5, nearly all the reported results fall between the two calculated curves. More importantly, following the evolution of the calculated $\Delta_{so}(n_1)$, one can find that the higher the electron concentration, the greater the splitting energy for a given $L_{so}$. This offers a route to enhance the spin splitting. We note that the reported data mainly fall into a narrow $n_1$ range of $1 \times 10^{13}$ - $2 \times 10^{14}$ $cm^{-2}$, which are far lower than the electron concentration in our samples. Considering that $L_{so}$ is equal to ~20 nm at low temperatures in both our samples [Fig. 3(c) and 3(d) respectively for S001 and S111], we calculated $\Delta_{so}$ by using this $L_{so}$ value. As seen in Fig. 5, the calculated $\Delta_{so}$ (solid red line) can reach to 26 meV when the electron concentration is close to a high value of $\sim 4 \times 10^{15}$ $cm^{-2}$ that falls inside the range of our samples. This explains why such a large $\Delta_{so}$ can emerge in our samples. With the origin of the large zero-field spin splitting clarified, we now turn to the out-of-plane AMR and the accompanying parallel-field magnetotransport.

## B. Parallel-field magnetotransport

We investigate the out-of-plane AMR effect with the magnetic field applied in the *x–z* plane, as shown in Fig. 6(b), where $\theta_1$ is an angle between the magnetic field and the sample-plane normal. Figure 6(a) shows the $R_s$ as a function of $\theta_1$ under varying field from 1 to 9 T at 2 K for S001. One can see a two-fold oscillation with two $R_s$ maxima respectively at $\theta_1 = 0^o$ and $180^o$ and with two minima at $\theta_1 = 90^o$ and $270^o$ for any given field. These minima are not equal to zero for each curve, indicating that the observed two-fold oscillation cannot be simply attributed to a Lorentz force effect. Notably, these minima increase progressively with increasing field from 1 to 9 T. This implies that there emerges positive MR in parallel field, the origin of which will be discussed later. Meanwhile, the oscillation amplitude increase under high fields, and a similar phenomenon appears in S111 (not shown). By using the relation $R_{\text{s}}(\theta_1) = R_{\text{s0}} + R_{\text{s1}}\cos(2\theta_1)$ (here, $R_{\text{s0}}$ and $R_{\text{s1}}$ are two constants), we fitted these two-fold oscillations. As seen in Fig. 6(a) for S001, the fitting curves (solid lines) follow the experimental data closely for any given field. We further defined the AMR as $\text{AMR} = [R_{\text{s}}(\theta_1) - R_{\text{min}}] / R_{\text{min}} \times 100\%$, where $R_{\text{min}}$ is the minimum $R_{\text{s}}$ at $\theta_1 = 90^{\text{o}}$. Figures 6(c) and 6(d) show the AMR under 9 T at selective temperatures for S001 and S111, respectively. The maxima in the oscillation exhibit a non-monotonic temperature dependence for both samples: for example at $\theta_1 = 0^{\text{o}}$, the maximum first increases with increasing temperature from 2 K to 10 K, above which it begins to decrease. This causes a giant AMR as large as 131% and 102% respectively for S001 and S111 at 10 K, which is far larger than those reported for some magnetic materials [70-72]. The non-monotonic temperature dependence of the AMR can be attributed to the different rates at which the out-of-plane and in-plane MR decrease with temperature (section 2 in supplementary material). Figures 6(e) and 6(f) show $R_{xy}$ as a function of $\theta_1$ under several selective fields at 2 K for S001 and S111, respectively. As can be seen in the figure, the $R_{xy}$ exhibits a well-developed cosine dependence on $\theta_1$ for both samples. And all these $R_{xy}$ vs $\theta_1$ plots can be well reproduced by the relation $R_{xy}(\theta_1) = R_{xy1}\cos(\theta_1)$ with a fitting parameter of $R_{xy1}$ (solid lines are fits). This suggests that the Lorentz force dominates the Hall data.

Figures 7(a) and 7(b) show parallel-field MR (we denote it as $\text{MR}_{//}$ hereafter) at selective temperatures respectively for S001 and S111. Here, $\text{MR}_{//}$ is defined as $\text{MR}_{//} = [R_{\text{s}//}(B) - R_{\text{s}}(B = 0\ \text{T})] / R_{\text{s}}(B = 0\ \text{T}) \times 100\%$, where $R_{\text{s}//}$ is the sheet resistance at $\theta_1 = 90^{\text{o}}$. As seen, $\text{MR}_{//}$ shows a shape similar to that of MR for any given temperature [see Figs. 2(c) and 2(d) respectively for S001 and S111], and it is also gradually suppressed with increasing temperature. Despite this similarity, the magnitude of the $\text{MR}_{//}$ is smaller than that of the MR for a given temperature for both samples. The difference in magnitude between $\text{MR}_{//}$ and MR explains why a large AMR exists [Figs. 6(c) and 6(d)]. Importantly, the classical disorder mechanism that has been proved to cause the linear MR cannot explain to the observed $MR_{//}$ for two reasons. First, the classical disorder mechanism applies only to two-dimensional systems [25,73]. Second, the classical disorder-induced MR arises from the mixture of Hall and longitudinal resistances according to the theory. It is noteworthy that the $R_{xy}$ is negligible at $\theta_1 = 90^{\mathrm{o}}$ (i.e., $R_{xy} \approx 0\ \Omega$), as seen in Figs. 6(e) and 6(f) respectively for S001 and S111. This makes the classical disorder mechanism invalid in parallel field (i.e, $\theta_1 = 90^{\mathrm{o}}$).

Then what causes $MR_{//}$? Given the observation that $MR_{//}$ appears predominantly at low temperatures, the unique layered structure of $SrTiO_3$ (Fig. 1) is reminiscent of the interlayer phase-coherent transport. In this picture, as shown in Fig. 7(e), some closed-loop electron trajectories are possibly formed due to the interlayer transport, with the normal to these trajectories parallel to the magnetic field [74-76]. This transport is proposed to give rise to a parallel-field quantum magnetoconductivity $\Delta\sigma_{//}$ that can be expressed as [77]

$$\Delta\sigma_{//}(B) = -\alpha_{//} G_0 \ln[1 + e\beta d^2 B^2 / (4\hbar B_{\varphi})], \tag{4}$$

where $\alpha_{//}$ should be equal to $\alpha$, $d$ is the distance between two adjacent conducting layers, and $\beta$ is determined by the relation between mean free path $l_{\mathrm{m}}$ and $d$. Specifically, $\beta = 1/3$ when $l_{\mathrm{m}} \ll d$, $\beta = d/(16l_{\mathrm{m}})$ when $l_{\mathrm{m}} \gg d$, and $d/(16l_{\mathrm{m}}) < \beta < 1/3$ for the intermediate condition. We firstly estimated $l_{\mathrm{m}}$ by using the relation $l_{\mathrm{m}} = \hbar\sqrt{2\pi n_{\mathrm{T}}} / \mu_{\mathrm{E}}$ where the total electron concentration $n_{\mathrm{T}} = n_1 + n_2$ and the effective electron mobility $\mu_{\mathrm{E}} = (n_1\mu_1 + n_2\mu_2)/n_{\mathrm{T}}$. The obtained $l_{\mathrm{m}}$ varies between 1 and 80 μm in the studied temperature range, which is far higher than distance between adjacent conducting layers (i.e., ~0.4 nm between $TiO_2$ layers for S001 and ~0.2 nm between Ti layers for S111). This indicates that the condition $l_{\mathrm{m}} \gg d$ may be valid. We thus substitute $\beta = d/(16l_{\mathrm{m}})$ into Eq. (4) to fit $\Delta\sigma_{//}$ that can be calculated by using $\Delta\sigma_{//} = 1/R_{\mathrm{s}//}(B) - 1/R_{\mathrm{s}}(B = 0\ \mathrm{T})$. However, it is found that the fitting is unsuccessful. We therefore considered that the intermediate condition may be satisfied, and directly fitted $\Delta\sigma_{//}$ using Eq. (4). During the fitting process, the value for $\beta d^2$ is regarded as a single fitting parameter. As shown in Figs. 7(c) and 7(d) respectively for S001 and S111, the calculated $\Delta\sigma_{//}$ can be well reproduced by Eq. (4). The extracted $\alpha_{//}$, as seen in Fig. 7(f), monotonously decreases with increasing temperature for both samples, similarly to the temperature dependence of $\alpha$ obtained from WAL analysis [Figs. 3(c) and 3(d) for S001 and S111]. Note, however, that $\alpha_{//}$ is less than $\alpha$, being approximately one-fifth of $\alpha$ for both samples. The difference can be attributed to the anisotropic effective mass of electrons (section 3 in supplementary material).

The extracted $L_{\varphi}$, as seen in Fig. 8(a), is consistent with that obtained from WAL analysis in both magnitude and temperature dependence for S111, and the same result is also obtained for S001 [not shown in Fig. 8(a) for clarity]. According to the relations $L_{\varphi} = (D\tau_{\varphi})^{0.5}$, $D = V_{\mathrm{F}}^{2}\tau_{\mathrm{tr}}/2$, $V_{\mathrm{F}} = \hbar k_{\mathrm{F}}/m^{*}$, and $k_{\mathrm{F}} = (2\pi n_{1})^{0.5}$, one can obtain $L_{\varphi} = \hbar(n_{1}\pi\tau_{\mathrm{tr}}\tau_{\varphi})^{0.5}/m^{*}$. From this expression, it can be found that $L_{\varphi}$ is related not only to $m^{*}$ but also to $\tau_{\mathrm{tr}}$ and $\tau_{\varphi}$. This may explain why $L_{\varphi}$, unlike $\alpha$, is not affected strongly by the anisotropic effective mass. The extracted $\beta d^{2}$ as a function of temperature is shown in Fig. 8(b). One can see that $\beta d^{2}$ decreases with increasing temperature for both samples, with the slightly larger values for S111 in the temperature range of 2-20 K. According to the constraints of the inequality $d/(16l_{\mathrm{m}}) < \beta < 1/3$, we can calculate the upper and lower bounds of $d$ in light of the distance of ~0.4 nm between $TiO_2$ layers for S001 (a larger upper bound is expected for S111). The calculated upper (lower) bound $d_{\mathrm{max}}$ ($d_{\mathrm{min}}$) as a function of temperature is shown in Fig. 8(c). Both bounds show a slight decrease as temperature increases. Strikingly, $d_{\mathrm{min}}$ varies between 18.5 and 48.9 nm. Namely, $d_{\mathrm{min}}$ is far larger than the distance of ~0.4 nm between $TiO_2$ layers, implying that the interlayer phase-coherent transport is not simply between nearest-neighbor atomic layers. One plausible picture is that several adjacent conducting layers behave effectively as two coherent layers separated by a larger distance, as shown schematically in Fig. 8(d). The large $d_{\mathrm{min}}$ value means that the thickness $t$ of the transport channel within $SrTiO_3$ is al least 18.5 nm.

In order to test this point, we calculated $t$ by using the relation $t = \sqrt{C\varepsilon_{\mathrm{r}}\mu_{\mathrm{E}}}$ where $C = 2.6125 \times 10^{-18}$ Vs and $\varepsilon_{\mathrm{r}}$ is the relative permittivity of $SrTiO_3$ [78]. The calculated $t$ value varies between 10 and 590 nm for both samples, which is comparable to the reported results [78-80]. Figure 8(c) depicts a temperature dependence of the calculated $t$ for both samples [filled triangles (stars) for S001 (S111)]. The calculated $t$ is nearly temperature independent below 10 K, but gradually decreases at high temperatures for both samples. This decrease can be attributed to the reductions of both $\varepsilon_{\mathrm{r}}$ and $\mu_{\mathrm{E}}$ at high temperatures [81]. More importantly, one can find that the calculated $t$ is larger than $d_{\min}$ except at 100 K. Assuming that there are two effective conducting layers in $SrTiO_3$ (i.e., $d \approx t$), we calculated $\beta$ according to the extracted $\beta d^2$. As shown in Fig. 8(e), the calculated $\beta$ satisfies the constraints $\beta_{\min} < \beta < 1/3$ [here, $\beta_{\min} = (0.4\ \mathrm{nm})/(16l_{\mathrm{m}})$ for S001]. This indicates that the observed $MR_{//}$ can be explained reasonably by the parallel-field transport theory of Eq. (4).

## C. Planar Hall effect and in-plane AMR

As discussed above, sample S111 does not exhibit a significant difference from sample S001 in terms of the spin-orbit coupling and the parallel-field magnetotransport. We further compared the planar Hall effect and the in-plane magnetotransport between two samples, with the magnetic field applied in the *x–y* plane [see Fig. 9(e)] where $\theta_2$ denotes the angle between the magnetic field and the current direction. To exclude the normal Hall contribution resulting from a possible out-of-plane field component, the planar Hall resistance $R_{xy}$ data are averaged at positive and negative magnetic fields. Figures 9(a) and 9(b) show $R_{xy}$ as a function of $\theta_2$ under varying field from 1 to 9 T at 2 K for S001 and S111, respectively. A clear two-fold oscillation emerges for both samples, with two minima respectively at $\theta_2 \approx 45^{\mathrm{o}}$ and $225^{\mathrm{o}}$ and with two maxima respectively at $\theta_2 \approx 135^{\mathrm{o}}$ and $315^{\mathrm{o}}$ for any given field. This is completely different from the Lorentz force-induced cosine dependence. Despite the same $\theta_2$ dependence of $R_{xy}$ in both samples, a relatively high oscillation amplitude appears for a given field in S111 compared with that in S001.

Two-fold planar Hall effect usually occurs in magnetic materials such as (Ga,Mn)As and manganites [82,83]. However, we find no evidence of the magnetic long-range order in our transport measurements (e.g., negative MR). This makes the magnetism-related origin impossible. Recently, the chiral anomaly was proposed as an origin of the planar Hall effect [84], which had been observed experimentally in some Dirac materials [85,86]. Accompanied by the planar Hall effect, the chiral anomaly can cause a minimum of the in-plane AMR when magnetic field is parallel to current direction (i.e., $\theta_2 = 0^{\mathrm{o}}$). But, as seen in Figs. 9(c) and 9(d) respectively for S001 and S111, a maximum $R_{\mathrm{S}}$ emerges when $\theta_2 = 0^{\mathrm{o}}$ for both samples, which rules out the chiral anomaly as an origin. Furthermore, the parametric plot pattern of $R_{xy}$ as a function of $R_{\mathrm{s}}$ should be concentric around the center for different fields if the chiral anomaly dominated transport behavior [87]. However, as shown in Fig. 9(f) for S111, a shock-wave pattern clearly appears, instead. This confirms that the observed planar Hall effect is not related to the chiral anomaly in our samples.

This leaves the anisotropic orbital MR as the most likely reason [88,89]. In this scenario, the planar Hall effect, together with the two-fold in-plane AMR, can emerge as long as the resistance is anisotropic. And $R_{xy}$ and $R_{\mathrm{S}}$ can be expressed as [90]

$$R_{xy} = -\Delta R_{\mathrm{am}} \sin\theta_2 \cos\theta_2, \tag{5}$$

$$R_{\mathrm{S}} = R_{\perp} - \Delta R_{\mathrm{am}} \cos^2\theta_2, \tag{6}$$

where $\Delta R_{\mathrm{am}}$ and $R_{\perp}$ are the oscillation amplitude and the sheet resistance for $\theta_2 = 90^{\mathrm{o}}$, respectively. We firstly use Eq. (5) to fit the planar Hall data. One can note that $R_{xy}$ is not exactly equal to zero for $\theta_2 = 0^{\mathrm{o}}$ under any given field in Figs. 9(a) and 9(b) respectively for S001 and S111, which must arise from a small misalignment between the field plane and the sample plane. In order to eliminate the effect of the misalignment, we add a constant offset to $\theta_2$ during fitting process. As seen in Figs. 9(a) and 9(b) respectively for S001 and S111, these $R_{xy}$ vs $\theta_2$ curves can be well described by Eq. (5) under any given field (solid red lines are fits). For $R_{\mathrm{S}}$ vs $\theta_2$ curves, a two-fold oscillation appears under all given fields from 1 T up to 9 T for S001 [Fig. 9(c)], whereas the four-fold oscillation emerges above 3 T for S111 [Fig. 9(d)]. Equation (6) is used to fit these two-fold $R_{\mathrm{S}}$ vs $\theta_2$ curves and a constant offset is also added into $\theta_2$ during fitting. As seen in Fig. 9(c) for S001, Eq. (6) describes the experimental data very well, while a perfect reproduction is also observed in Fig. 9(d) in the field range of 1-3 T for S111.

For describing $R_S$ vs $\theta_2$ curves with the emergence of the four-fold oscillation above 3 T in Fig. 9(d) for S111, we add a four-fold term into Eq. (6), yielding an equation $R_S = R_\perp - \Delta R_{\mathrm{am}} \cos^2 \theta_2 + P_4 \cos 4\theta_2$, where $P_4$ is a fitting parameter. We use the equation to fit the $R_S$ vs $\theta_2$ curves above 3 T. As seen in Fig. 9(d), the fitted curves follow the measured curves closely. The appearance of the four-fold oscillation components has been reported in (110)-oriented $LaAlO_3/SrTiO_3$ heterostructures in which it was proposed to originate from the crystal symmetry [91]. The crystal symmetry-caused four-fold component is also found in (111)-oriented $LaVO_3/SrTiO_3$ heterostructures [92]. Intuitively, it therefore seems reasonable to attribute the observed four-fold oscillation to the crystal symmetry in S111. It should be emphasized that the observed four-fold oscillation is gradually suppressed with increasing temperature and it vanishes above ~20 K (section 4 in supplementary material). This leads us to consider another possibility unrelated to the crystal symmetry. In a metallic disorder system with the large spin splitting like our samples, the in-plane magnetic field can cause spin scattering that is proposed to induce the four-fold AMR at low temperatures [18,93,94]. As a consequence, the four-fold component observed only in S111 may arise from the spin scattering that is more likely to occur due to the lower disorder and/or the distinct spin texture of the (111) interface, although a definitive microscopic origin needs further study.

## IV. CONCLUSION

In summary, we have comparatively studied the high-electron-concentration magnetotransport properties of (001)- and (111)-oriented $Al_2O_3/SrTiO_3$ heterostructures. The high electron concentration produces a giant zero-field spin splitting at both interfaces, offering a possible route to enhance spin splitting. At low temperatures, the large out-of-plane AMR coexists with a pronounced $MR_{//}$. The $MR_{//}$ can be described by the interlayer phase-coherent transport. The extracted effective interlayer spacing and channel thickness indicate that several adjacent conducting layers can be equivalently regarded as two conducting layers, and that the transport channel extends into the $SrTiO_3$ substrate. The anisotropic orbital MR, rather than the chiral anomaly, accounts for the planar Hall effect and the two-fold in-plane AMR.

## ACKNOWLEDGEMENTS

This work was supported by National Natural Science Foundation of China (No. 12274319) and National Key Research and Development Program (No. 2024YFA1208400).

Figure 1

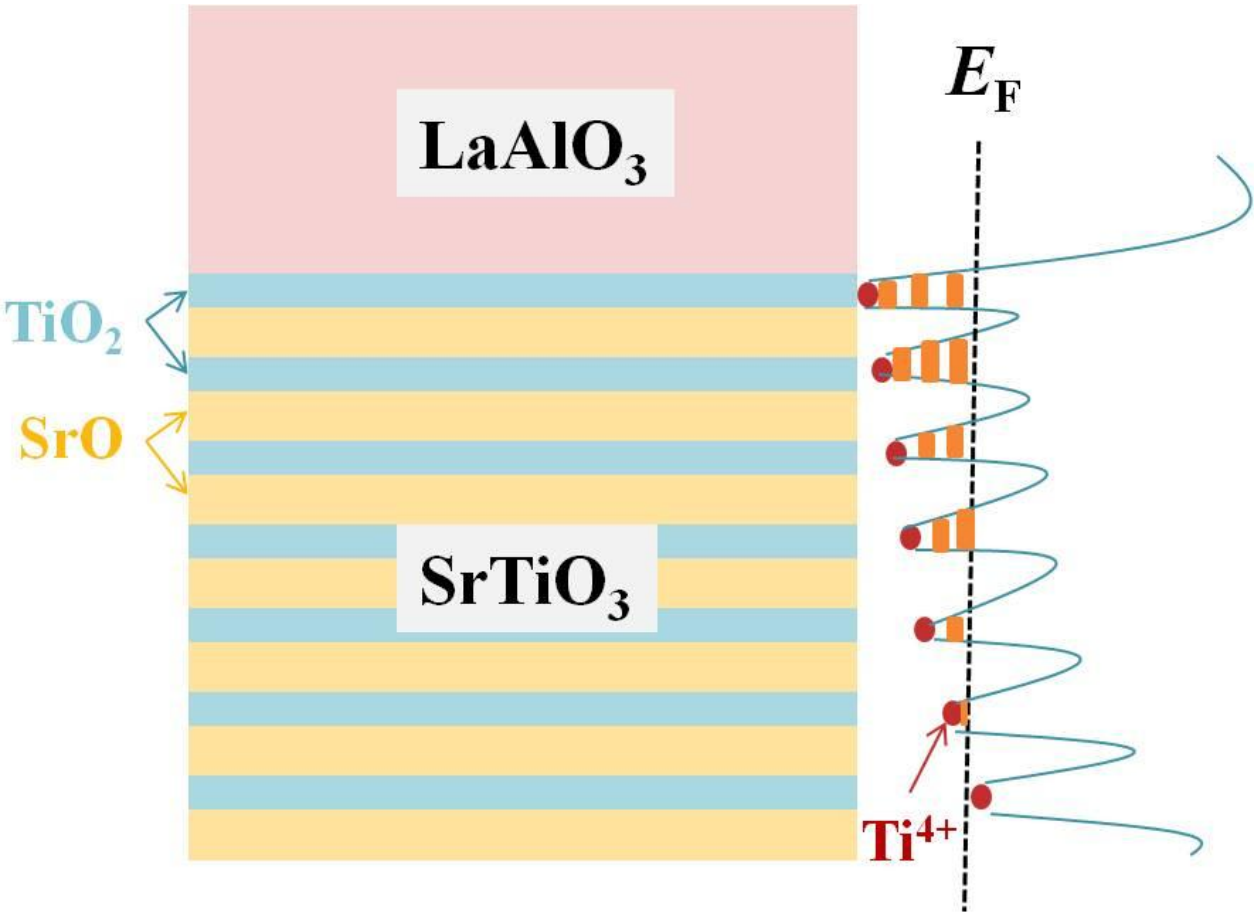

**Figure 1** Sketch of (001)-oriented $LaAlO_3/SrTiO_3$ heterostructures. On right is a schematic depiction of the energy band structure.

# Figure 2

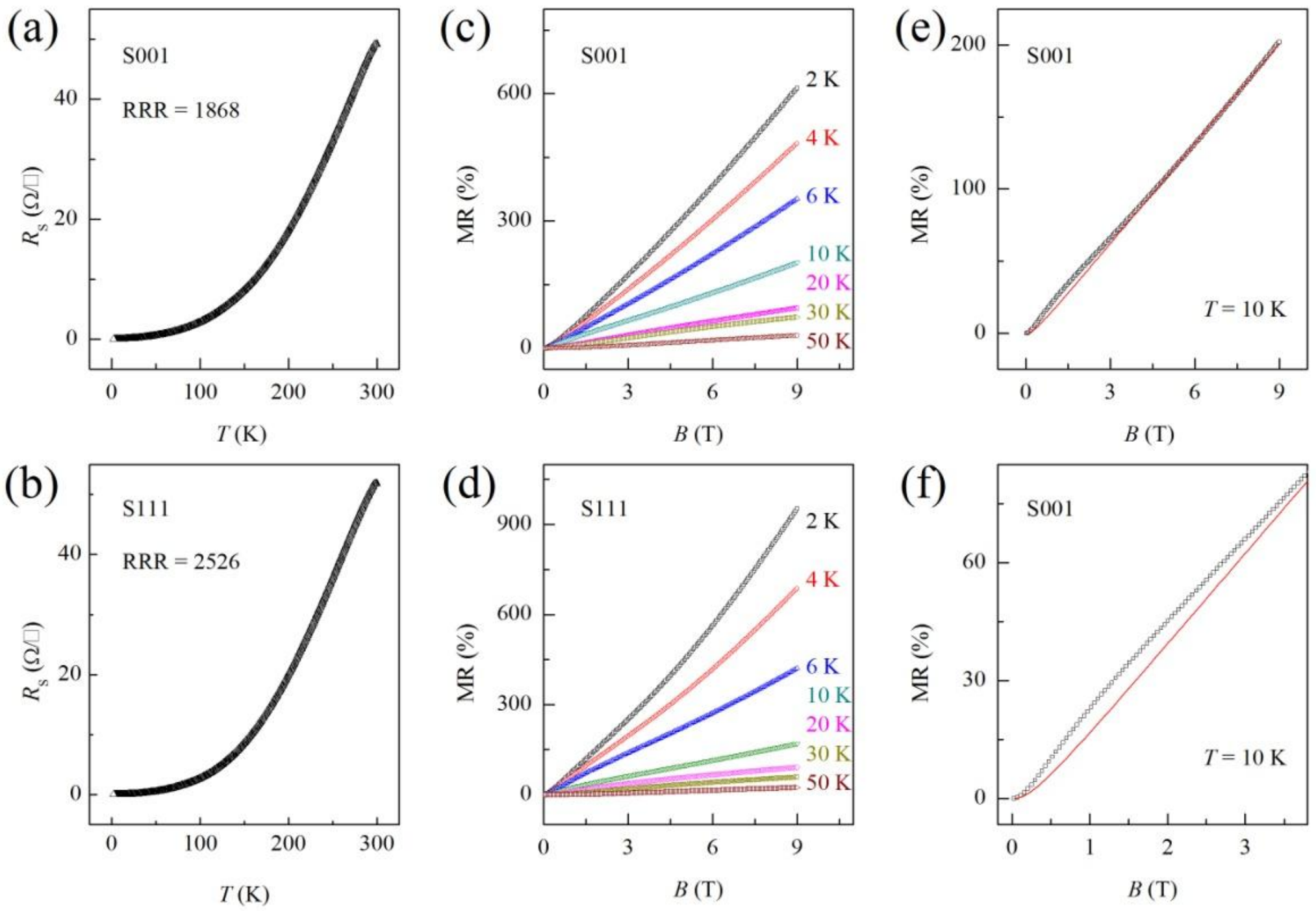

**Figure 2** (a) and (b) show sheet resistance $R_s$ as a function of temperature for samples S001 and S111, respectively. Magnetoresistance (MR) at various temperatures is given in (c) and (d) for S001 and S111. (e) MR with a fit (red line) at 10 K for S001. (f) shows the same data given in (e) but with a lower field range.

Figure 3

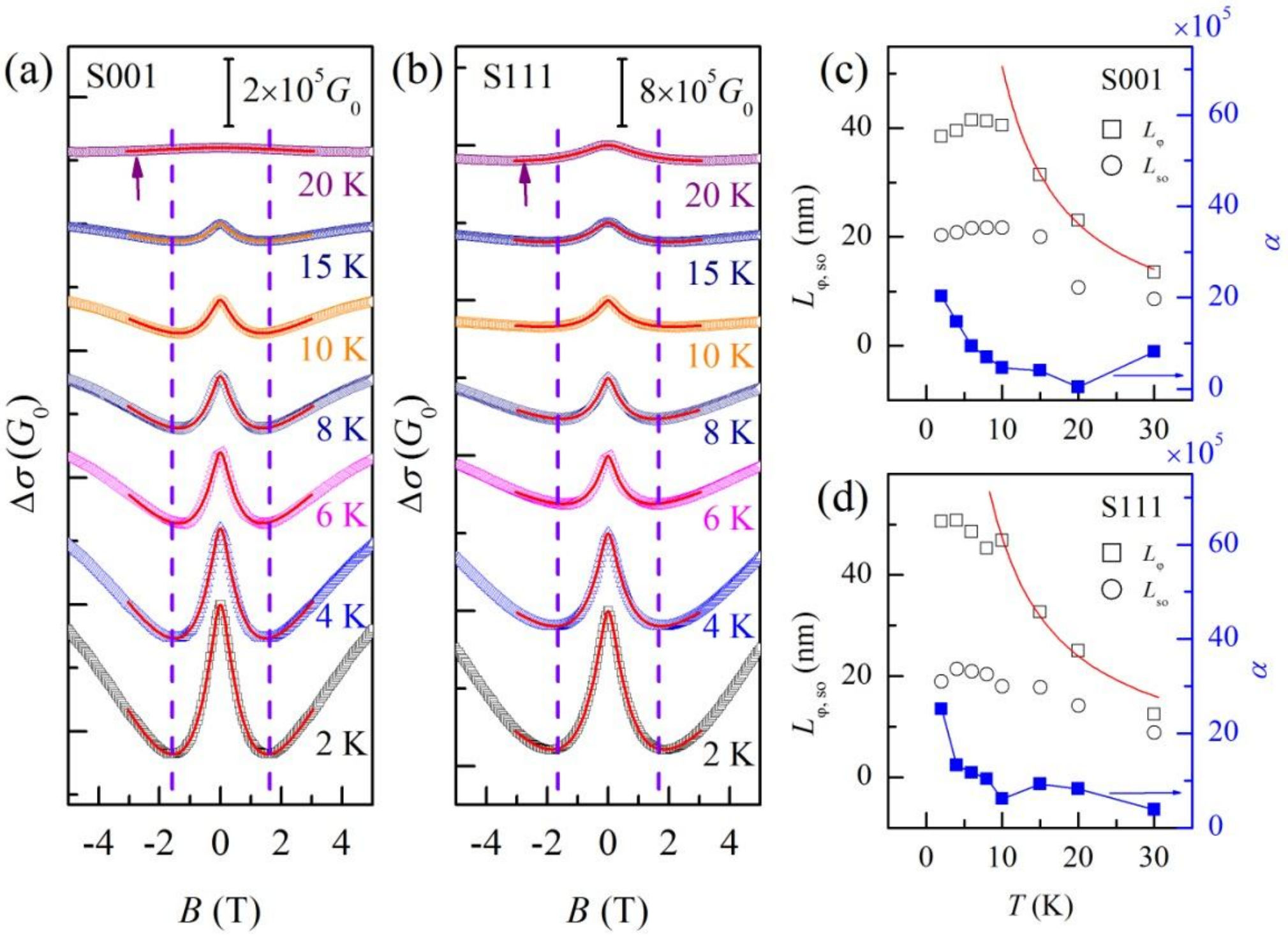

**Figure 3** Quantum magnetoconductivity $\Delta\sigma$ at various temperatures for (a) S001 and (b) S111. The curves are vertically shifted for clarity. Solid lines are fits according to the HLN model. Three fit-obtained parameters ($L_\varphi$, $L_{so}$, and $\alpha$) as a function of temperature for (c) S001 and (d) S111. The red solid lines are fits according to the relation $L_\varphi = C / T(\ln T)^{0.5}$ ($C$ is a constant).

# Figure 4

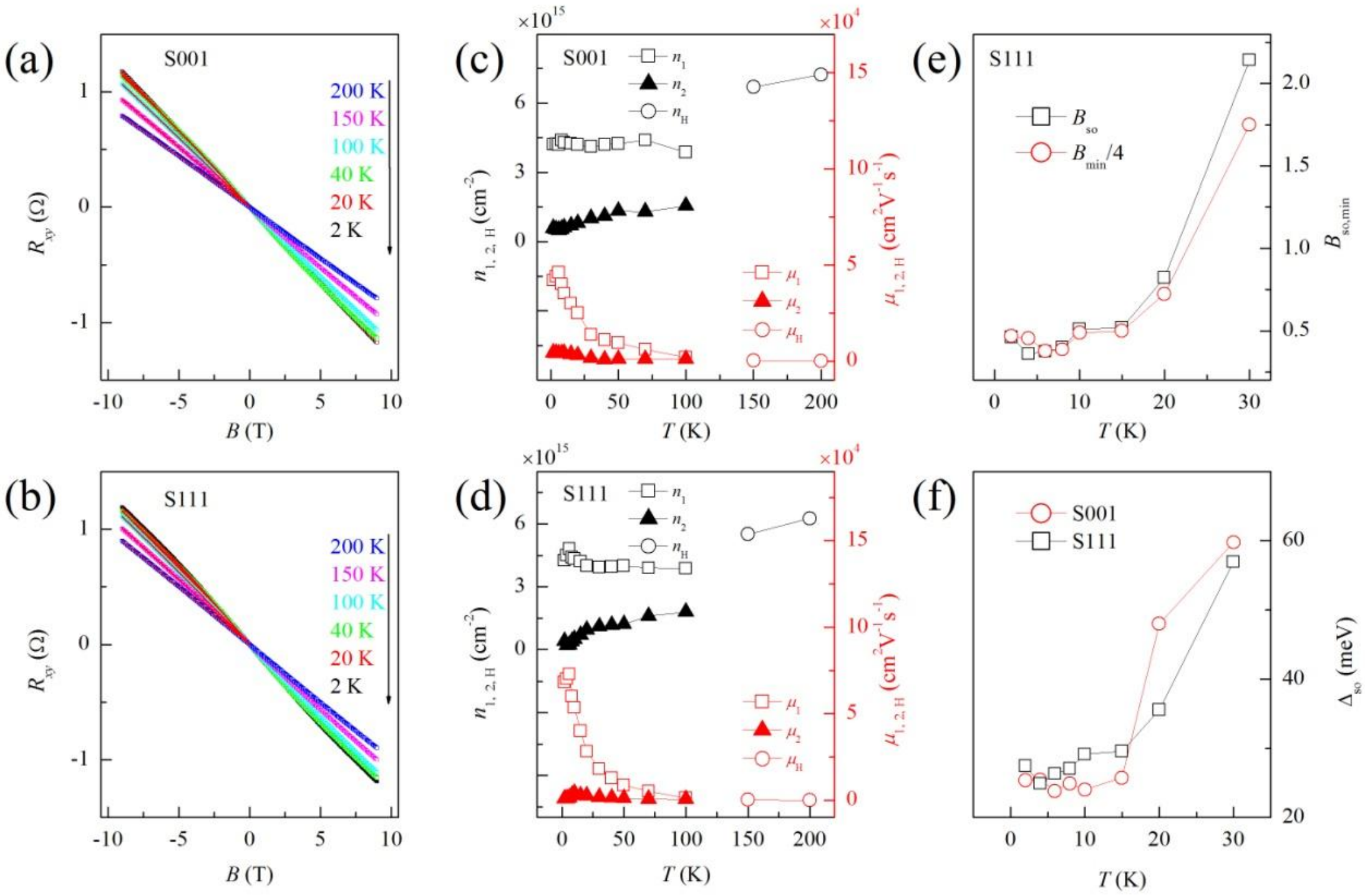

**Figure 4** Hall resistance $R_{xy}$ as a function of field at various temperatures for (a) S001 and (b) S111. Solid lines in the field range of -9 – 0 T are fits according to Eq. (2). The fit-obtained parameters as a function of temperature for (c) S001 and (d) S111. (e) A comparison between $B_{so}$ and $B_{min}/4$ for S111. (f) The spin splitting energy $\Delta_{so}$ as a function of temperature for both samples.

Figure 5

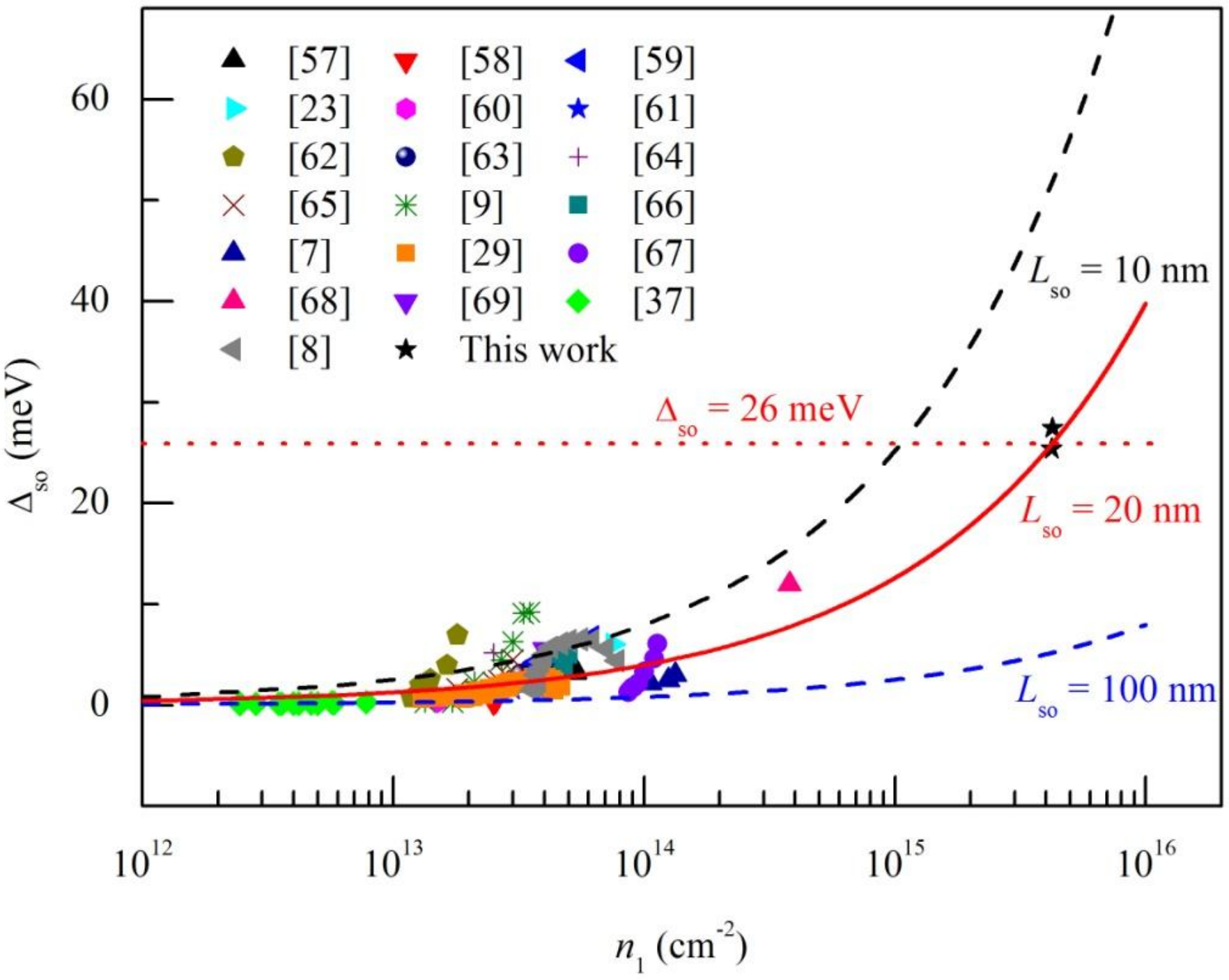

**Figure 5** Spin splitting energy $\Delta_{so}$ as a function of electron concentration $n_1$ at low temperatures. The data points are reported to be measured in the temperature range of 1.5–3 K, with most measurements taken at 2 K. Two dashed lines are the calculated $\Delta_{so}(n_1)$ according to Eq. (3) with $L_{so} = 10$ nm and 100 nm. And solid line is the calculated curve with $L_{so} = 20$ nm. Dotted line marks $\Delta_{so} = 26$ meV.

# Figure 6

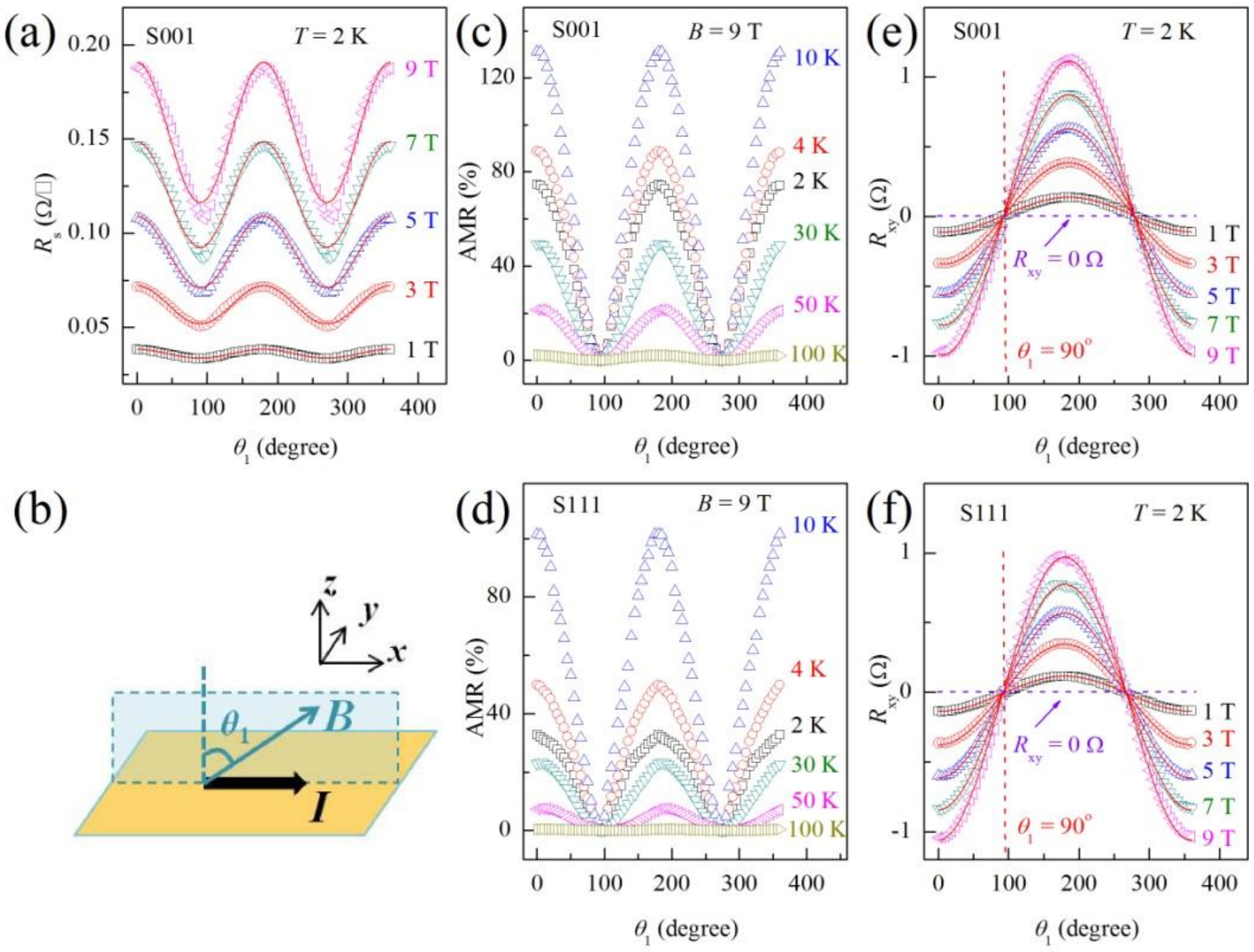

**Figure 6** (a) $R_{\mathrm{s}}$ as a function of titled angle $\theta_1$ at selective magnetic field and 2 K for sample S001. Solid lines are fits according to the relation $R_{\mathrm{s}}(\theta_1) = R_{\mathrm{s0}} + R_{\mathrm{s1}} \cos(2\theta_1)$. (b) Sketch of experimental configuration for tilted measurements. Magnetic field is within the *x-z* plane. (c) and (d) show anisotropic magnetoresistance (AMR) at selective temperatures and 9 T for S001 and S111, respectively. (e) and (f) show $R_{xy}$ as a function of $\theta_1$ at selective magnetic fields and 2 K for S001 and S111, respectively. Solid lines are fits according to $R_{xy}(\theta_1) = R_{xy1} \cos(\theta_1)$.

Figure 7

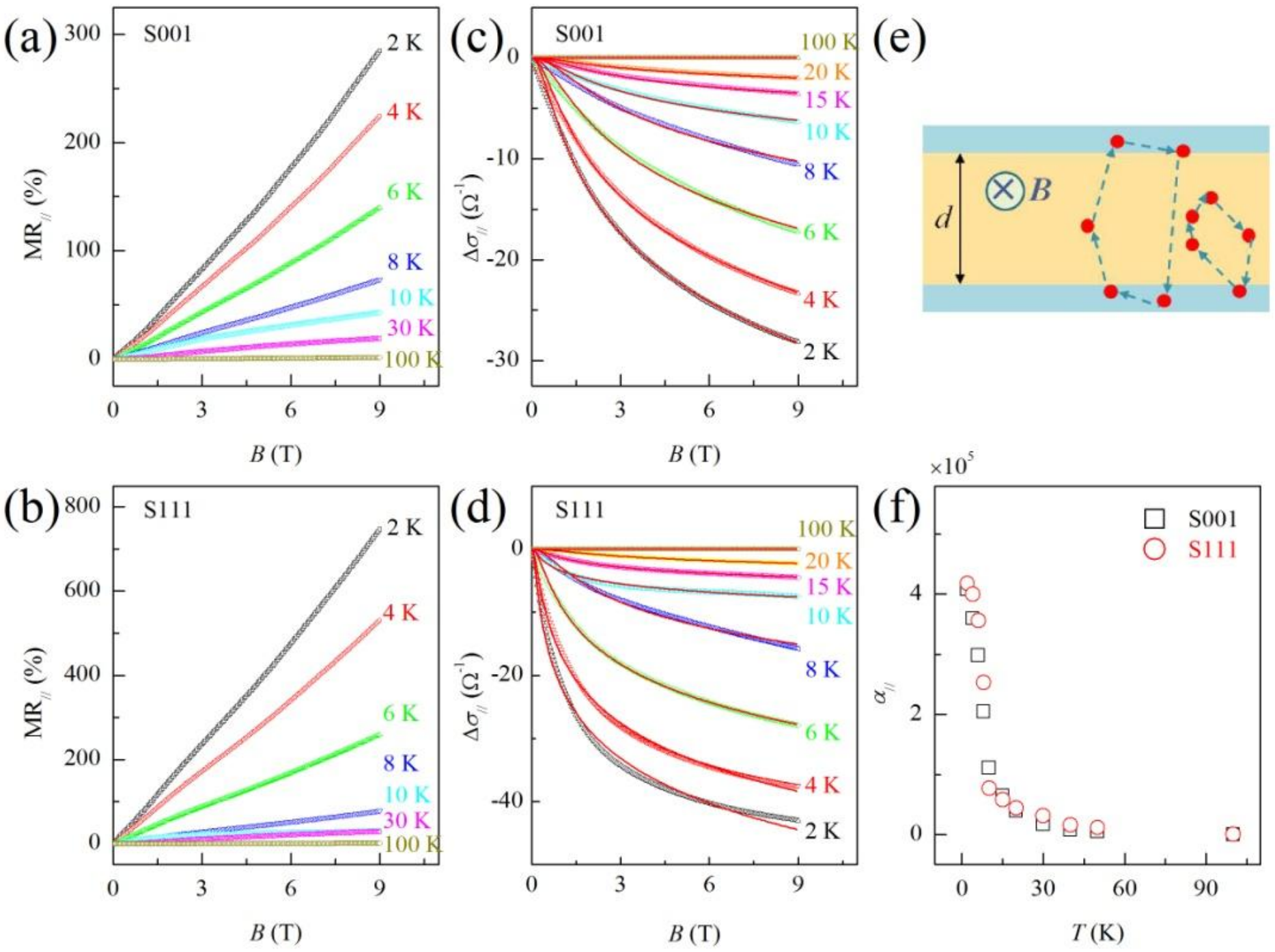

**Figure 7** (a) and (b) show parallel magnetoresistance ($MR_{//}$) as a function of parallel field (i.e., $\theta_1 = 90^{\mathrm{o}}$) at various temperatures for S001 and S111. (c) and (d) show $\Delta\sigma_{//}$ as a function of field at various temperatures for S001 and S111, respectively. Solid lines are fits according to Eq. (4). (e) Schematic cross-sectional view of possible closed-loop electron trajectories. Red filled circles represent some possible impurities. (f) The extracted $\alpha_{//}$ as a function of temperature for both samples.

# Figure 8

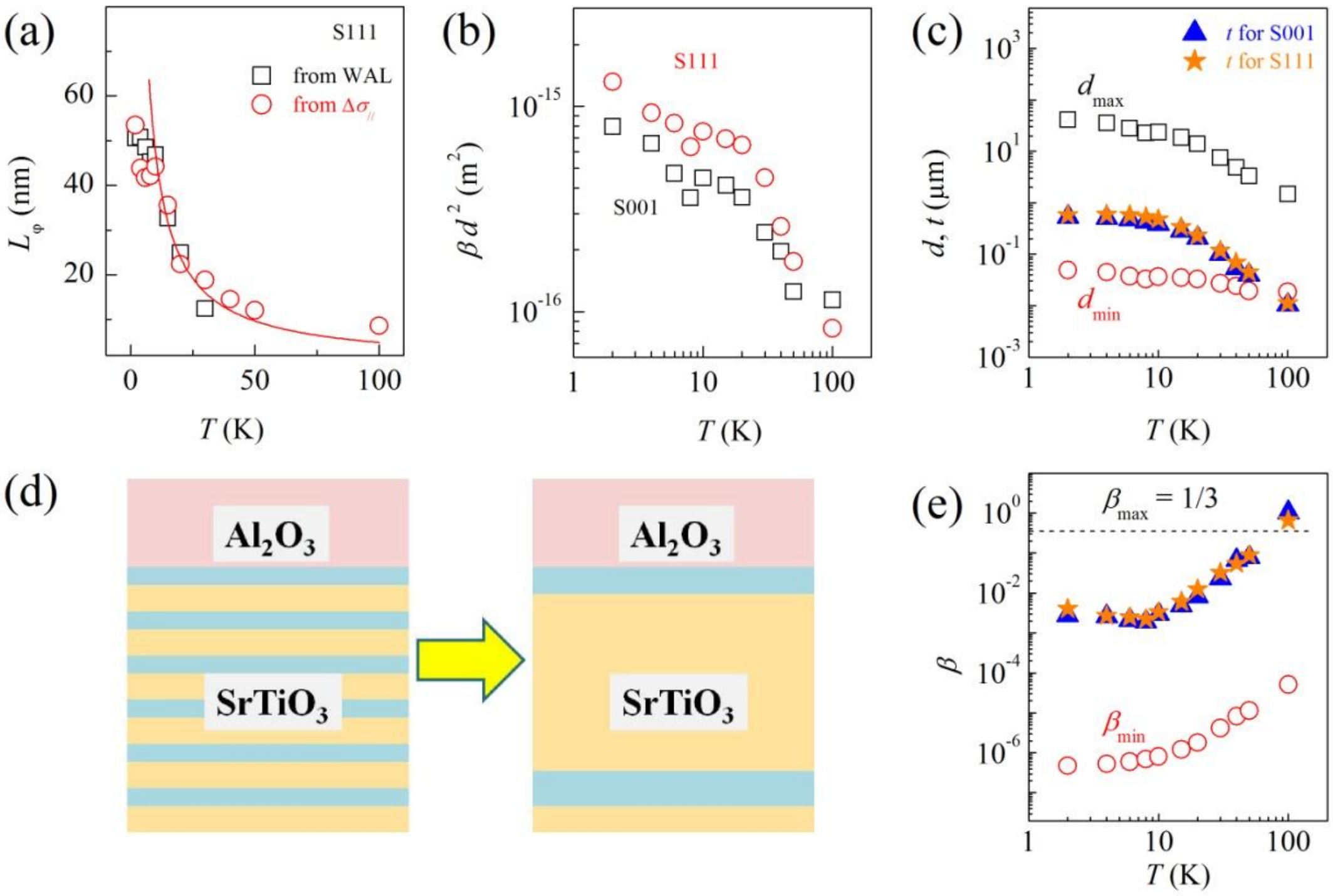

**Figure 8** (a) The extracted $L_\varphi$ as a function of temperature for S111. Solid line is a fit according to the relation $L_\varphi = C / T(\ln T)^{0.5}$. (b) The extracted $\beta d^2$ as a function of temperature for both samples. (c) The calculated $d$ and $t$ as a function of temperature. (d) The sketch of sample structure. Several adjacent conducting layers in $SrTiO_3$ behave effectively as two coherent layers. (e) The parameter $\beta$ as a function of temperature.

Figure 9

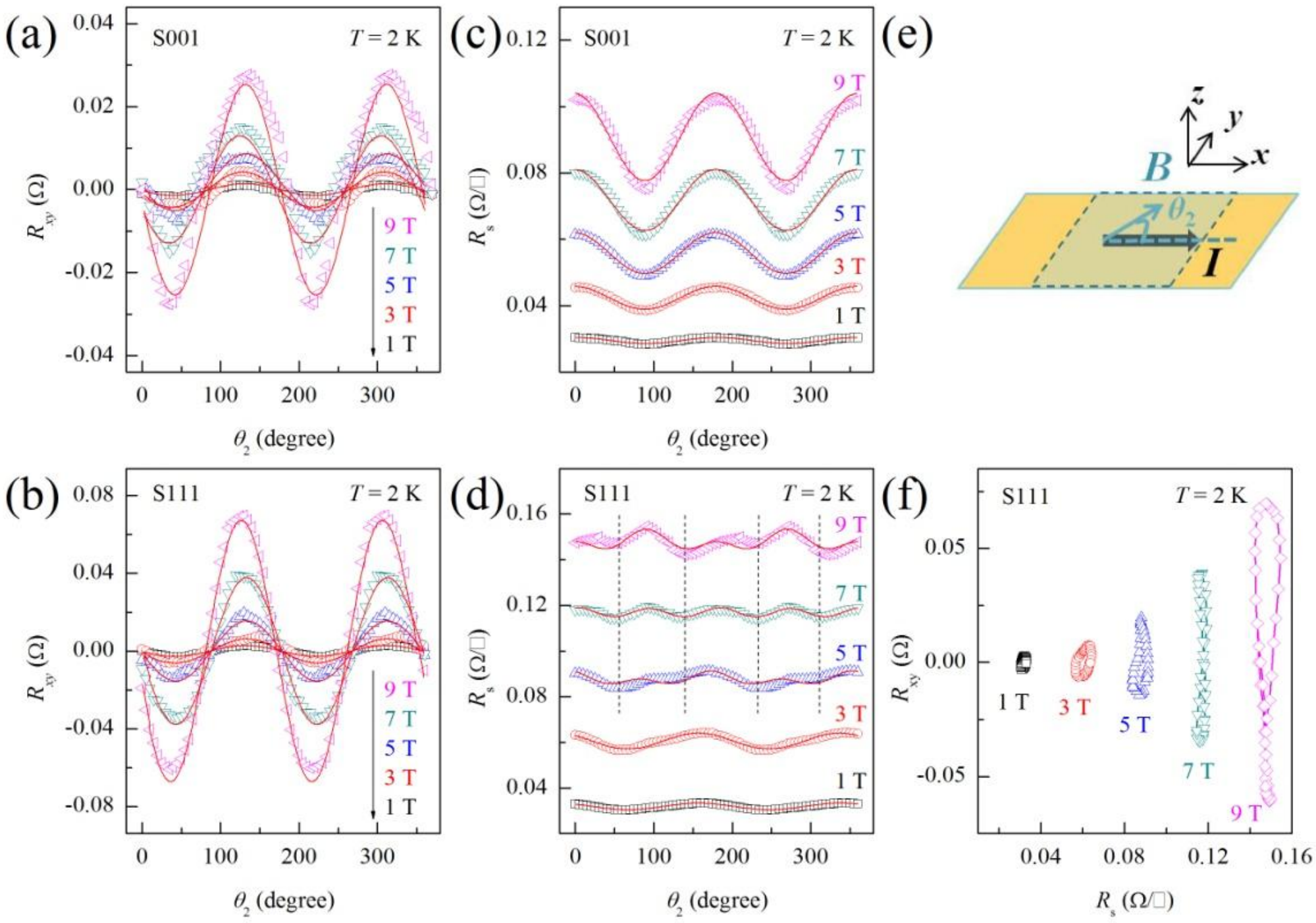

**Figure 9** In-plane Hall resistance $R_{xy}$ as a function of $\theta_2$ under various fields at 2 K for (a) S001 and (b) S111. Solid lines are fits according to Eq. (5). (c) and (d) show $R_s$ as a function of $\theta_2$ under various fields at 2 K for S001 and S111, respectively. Solid lines are fits. (e) Sketch of experimental configuration. Magnetic field is within the sample plane (i.e., *x-y* plane). (f) Parametric plots of $R_{xy}$ as a function of $R_s$ at 2 K under various selective fields for S111.

# Supplementary material for:

# Giant zero-field spin splitting and parallel-field magnetoresistance in (001)- and (111)-oriented $Al_2O_3/SrTiO_3$ heterostructures with high electron concentration

Zhu Qin,[1,*] Ding Bang Zhou[1,2,*] Yang Yang,[1] Liefeng Feng,[1] and Kuang Hong Gao[1,†]

[1]*Tianjin Key Laboratory of Low Dimensional Materials Physics and Preparing Technology, Department of Physics, Tianjin University, Tianjin 300354, China*

[2]*Analysis and Testing Center of Tianjin University, Tianjin 300072, China*

## 1. The weak antilocalization (WAL) effect

We firstly fitted the MR curves at various temperatures by using the relation $\mathrm{MR} = (k^2B^2 + a^2)^{0.5} - a$ ($k$ and $a$ are two constants) in which the classical disorder-induced two MR components [i.e., quadratic (linear) MR at low (high) fields] are included. Then one can obtain $\Delta(\mathrm{MR})$ after the disorder-induced MR components are subtracted. Last, we can obtain the sheet resistance $R_{\mathrm{s}}$ by $R_{\mathrm{s}}(B) = [R_{\mathrm{s}}(B = 0\,\mathrm{T}) \times \Delta(\mathrm{MR})] + R_{\mathrm{s}}(B = 0\,\mathrm{T})$. As seen in Fig. S1 for S001 as an example, a series of typical weak antilocalization (WAL) curves is observed at various temperatures.

Quantum conductivity $\Delta\sigma_{3\mathrm{D}}$ was further calculated by using relation $\Delta\sigma_{3\mathrm{D}} = [1/R_{\mathrm{s}}(B) - 1/R_{\mathrm{s}}(B = 0\,\mathrm{T})]/t$ where $t$ is the thickness of the transport channel [$t \approx 0.5\,\mu\mathrm{m}$ according to the data in Fig. 8(c)]. As shown in Fig. S2(a), the WAL-induced peak near zero field is gradually suppressed with increasing temperature. For a three-dimensional transport system, $\Delta\sigma_{3\mathrm{D}}$ can be expressed as [S1]

$$\Delta\sigma_{3\mathrm{D}} = -\frac{\alpha' e^2}{2\pi^2 h}\sqrt{\frac{eB}{\hbar}}\left[\frac{1}{2} f\left(\frac{B}{B_{\varphi}}\right) - \frac{3}{2} f\left(\frac{B}{B_{\mathrm{i}} + \frac{2}{3}B_{\mathrm{s}} + \frac{4}{3}B_{\mathrm{so}}}\right)\right], \tag{S1}$$

[*]These authors contribute equally to this work.

[†]Corresponding author: khgao@tju.edu.cn

where $f(x) = \sum_{n=0}^{\infty} \left[ 2(n+1+x^{-1})^{1/2} - 2(n+x^{-1})^{1/2} - (n+0.5+x^{-1})^{-1/2} \right]$, $\alpha'$ is the anisotropy parameter, $B_{\mathrm{i}}$ is the inelastic scattering field, $B_{\mathrm{s}}$ is the magnetic scattering field, and $B_{\varphi} = B_{\mathrm{i}} + 2B_{\mathrm{s}}$. Note that $\alpha'$ is introduced because of the anisotropic effective mass of electrons (section 3 in supplementary materials), as done in three-dimensional weak localization theory [S2,S3]. For a transport system without magnetic impurity like our samples, $B_{\mathrm{s}}$ should be negligible. We therefore fitted $\Delta\sigma_{\mathrm{3D}}$ by using Eq. (S1) with three parameters $\alpha'$, $L_{\varphi}$, and $L_{\mathrm{so}}$ in the light of $B_{\varphi} = \hbar / (4eL_{\varphi}^{2})$ and $B_{\mathrm{so}} = \hbar / (4eL_{\mathrm{so}}^{2})$. As seen in Fig. S2(a), the experimental curves can be reproduced by the three-dimensional WAL theory (solid red lines are fits). The extracted three parameters as a function of temperature are shown in Fig. S2(b). From these data, one can find that the fitting is invalid due to two reasons. First, the extracted $\alpha'$ is very large (on the order of $10^{6}$), which is unphysical. Second, the extracted $L_{\mathrm{so}}$ is smaller than the reported values of 10-100 nm in $SrTiO_3$-based transport systems.

## 2. The non-monotonic temperature dependence of the AMR

Considering that $\mathrm{MR} = [R_{\mathrm{s}}(B) - R_{\mathrm{s}}(B = 0\ \mathrm{T})] / R_{\mathrm{s}}(B = 0\ \mathrm{T}) \times 100\%$ and $\mathrm{MR}_{//} = [R_{\mathrm{s}//}(B) - R_{\mathrm{s}}(B = 0\ \mathrm{T})] / R_{\mathrm{s}}(B = 0\ \mathrm{T}) \times 100\%$, one can find that the difference between the two quantities $\Delta_{\mathrm{MR}} = [R_{\mathrm{s}}(B) - R_{\mathrm{s}//}(B)] / R_{\mathrm{s}}(B = 0\ \mathrm{T})$. For the AMR under given $\theta_1$, $\mathrm{AMR} = [R_{\mathrm{s}}(B) - R_{\mathrm{s}//}(B)] / R_{\mathrm{s}//}(B) \times 100\%$. Substituting $\Delta_{\mathrm{MR}}$ into this expression, we obtain a new relation $\mathrm{AMR} = \Delta_{\mathrm{MR}} \times [R_{\mathrm{s}}(B = 0\ \mathrm{T})] / R_{\mathrm{s}//}(B)]$. It can be seen from this relation that the AMR depends on $\Delta_{\mathrm{MR}}$ and the ratio $R_{\mathrm{s}}(B = 0\ \mathrm{T})] / R_{\mathrm{s}//}(B)$.

Figure S3(a) shows MR and $\mathrm{MR}_{//}$ as a function of temperature under $B = 9\ \mathrm{T}$ for S001. Both quantities decrease with increasing temperature, but the decrease in MR is relatively fast compared with that in $\mathrm{MR}_{//}$. Figure S3(b) shows $\Delta_{\mathrm{MR}}$ and the $R_{\mathrm{s}}(B = 0\ \mathrm{T})] / R_{\mathrm{s}//}(B = 9\ \mathrm{T})$ as a function of temperature. $\Delta_{\mathrm{MR}}$ decreases with temperature while the $R_s(B = 0\ \mathrm{T})]/R_{s//}(B = 9\ \mathrm{T})$ exhibits a reverse temperature dependence. Apparently, there will appear a maximum AMR in the intermediate temperature region. Figure S3(c) shows the calculated AMR as a function of temperature. Clearly, there emerges a non-monotonic temperature dependence of the AMR with a peak near 10 K, which is consistent with the observations in Figs. 6(c) and 6(d) respectively for S001 and S111.

## 3. Three-dimensional anisotropy of the MR

For the magnetic field applied in the *x–z* plane [Fig. S4(a)], we found a three-dimensional anisotropy of the MR that has been widely reported in layered materials [S4]. Figure S4(b) shows the MR at various tilted angles $\theta_1$ at 10 K for S001. One can see that the MR is suppressed progressively as $\theta_1$ increases from $0^{o}$ up to $90^{o}$. But even when $\theta_1 = 90^{o}$, the MR does not disappear ($\mathrm{MR} = 27\%$ for $B = 9\ \mathrm{T}$), indicating a three-dimensional anisotropy. This implies that there exists the interlayer transport, supporting the parallel-field transport theories [74-76]. Regarding the three-dimensional anisotropy, $R_s$ can demonstrate the scaling behavior: $R_s(B, \theta_1) = R_s(\varepsilon_{\theta_1} B)$ with a scaling factor

$$\varepsilon_{\theta_1} = (\cos^2 \theta_1 + \gamma^{-2} \sin^2 \theta_1)^{1/2}. \tag{S2}$$

Here, $\gamma^2$ is the ratio of the electron effective mass for $\theta_1 = 0^{o}$ and $90^{o}$. As shown in Fig. S4(c), all the MR curves at various tilted angles are collapsed onto a single curve with a field scaling. From the scaling analysis, $\varepsilon_{\theta_1}$ can be extracted. The extracted $\varepsilon_{\theta_1}$ as a function of $\theta_1$ at two given temperatures is shown in Fig. S4(d). One can see that the $\theta_1$ dependence of $\varepsilon_{\theta_1}$ can be well described by Eq. (S2) (solid lines are fits). The fit-obtained $\gamma$ varies between 2 and 8 in the temperature range of 2-100 K. These values are comparable to the reported results in some typical layered materials such as 2-5 in $WTe_2$ [S4], ~9 in $YBa_2Cu_3O_7$ [S5], 5.4 in $HfTe_5$ [S6], and 2-6 in $TaNiTe_5$ [42].

Importantly, as shown in Fig. S4(e) and S4(f) respectively for S001 and S111, we find that $\alpha$ is approximately equal to the value for $\gamma\alpha_{//}$ in the studied temperature region. This hints that the difference between $\alpha$ and $\alpha_{//}$ can be attributed to the anisotropic effective mass of electrons, the reason for which needs further study.

## 4. The temperature dependence of the in-plane magnetotransport

The in-plane $R_s(\theta_2)$ under 9 T at various temperatures for S111 is shown in Fig. S5. A clear four-fold oscillation is observed at 4 K. As temperature increases, the four-fold oscillation is gradually suppressed. When temperature is up to 30 K, the observed four-fold oscillation is invisible and only two-fold oscillation remains. The appearance of the four-fold component at low temperatures may be related to the spin scattering.

## Supplementary References

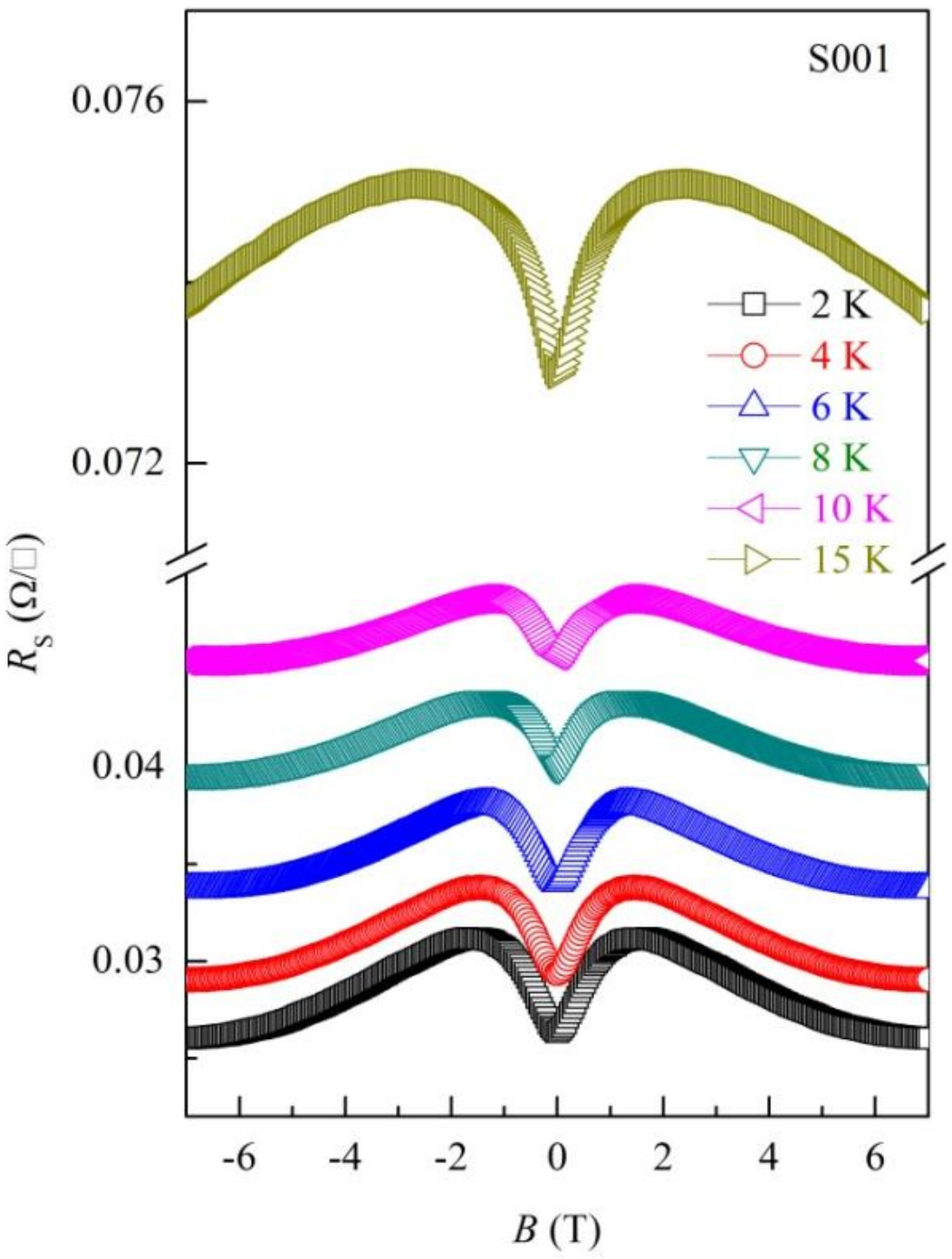

Supplementary Fig. S1 The sheet resistance $R_s$ as a function of field at selective temperatures for S001 after the disorder-induced MR components are subtracted.

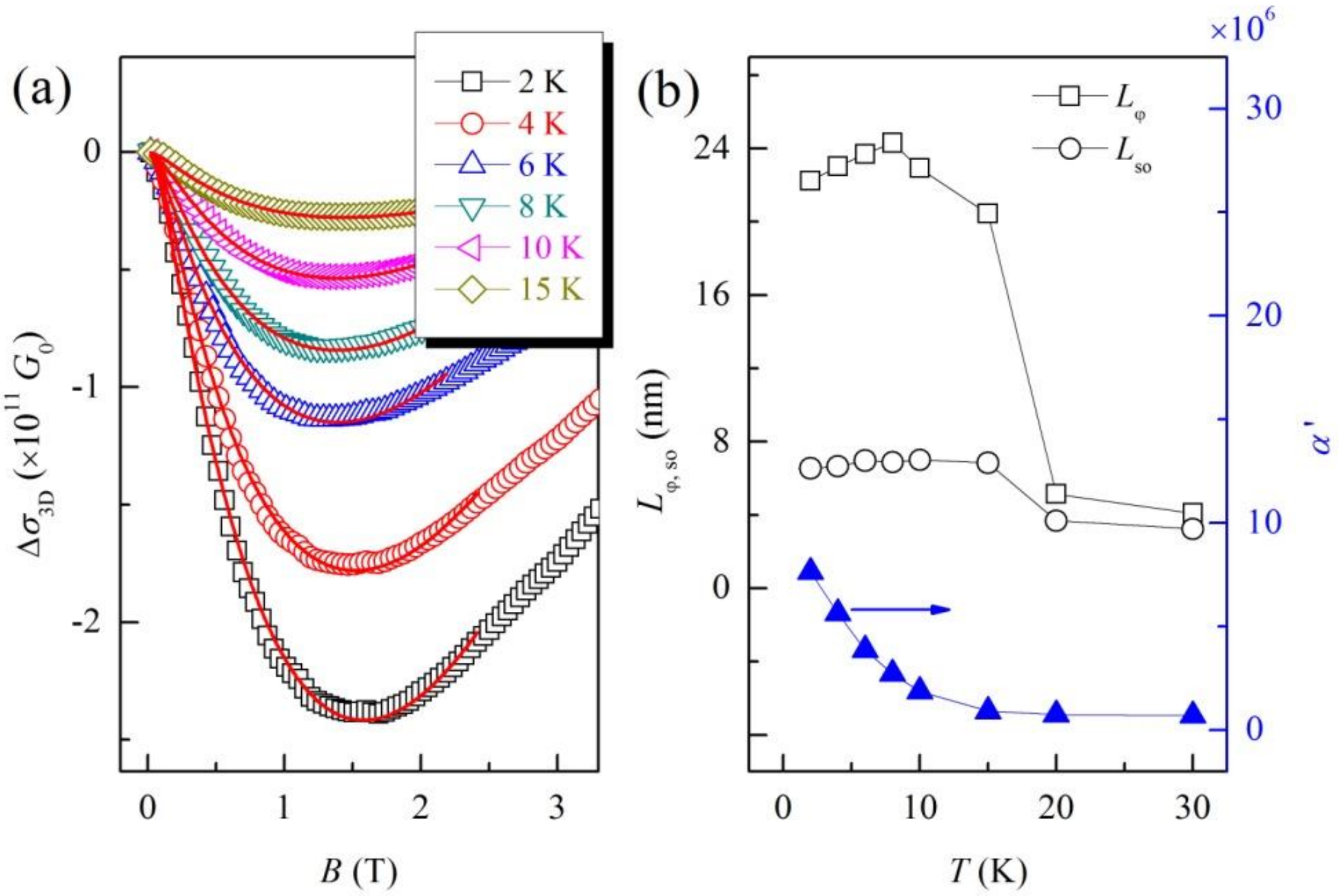

Supplementary Fig. S2 (a) Quantum magnetoconductivity $\Delta\sigma$ at various temperatures for S001. Solid red lines are fits according to Eq.(S1). (b) Three extracted parameters ($L_{\varphi}$, $L_{so}$, and $\alpha'$) as a function of temperature for S001.

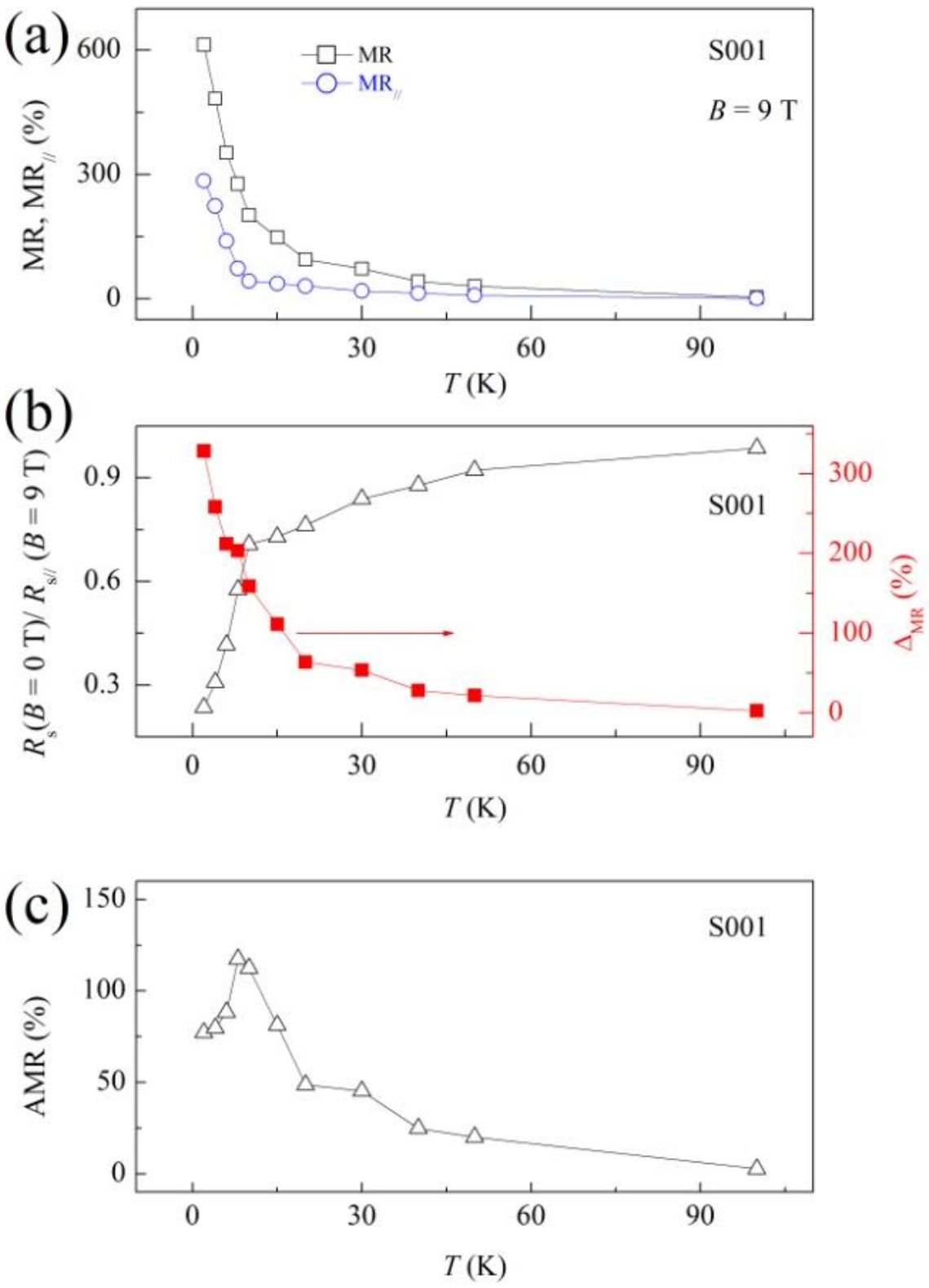

Supplementary Fig. S3 (a) MR and $MR_{//}$ as a function of temperature under 9 T for S001. (b) $R_{\mathrm{s}}(B=0\,\mathrm{T})/R_{\mathrm{s}//}(B=9\,\mathrm{T})$ and $\Delta_{\mathrm{MR}}$ as a function of temperature for S001. (c) AMR as a function of temperature under 9 T for S001.

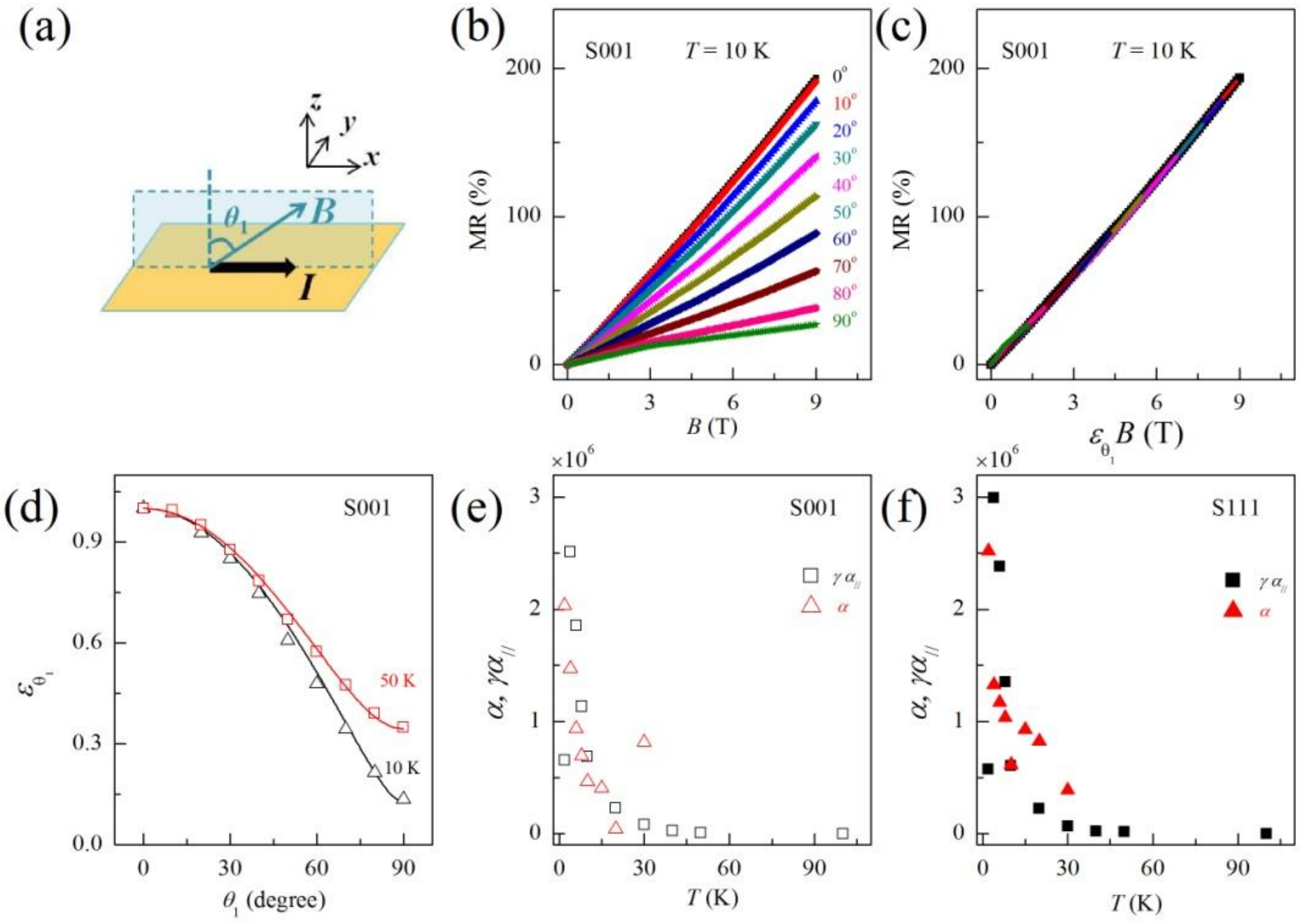

Supplementary Fig. S4 (a) Sketch of experimental configuration. Magnetic field is in the *x-z* plane. (b) MR at various tilted angles ($\theta_1$) at 10 K for S001. (c) The same data in (b) with field $B$ multiplied by a factor $\varepsilon_{\theta_1}$. (d) $\varepsilon_{\theta_1}$ as a function of $\theta_1$ at 10 K and 50 K. Solid lines are fits according to Eq. (S2). (e) and (f) show $\alpha$ and $\gamma\alpha_{//}$ as a function of temperature respectively for S001 and S111.

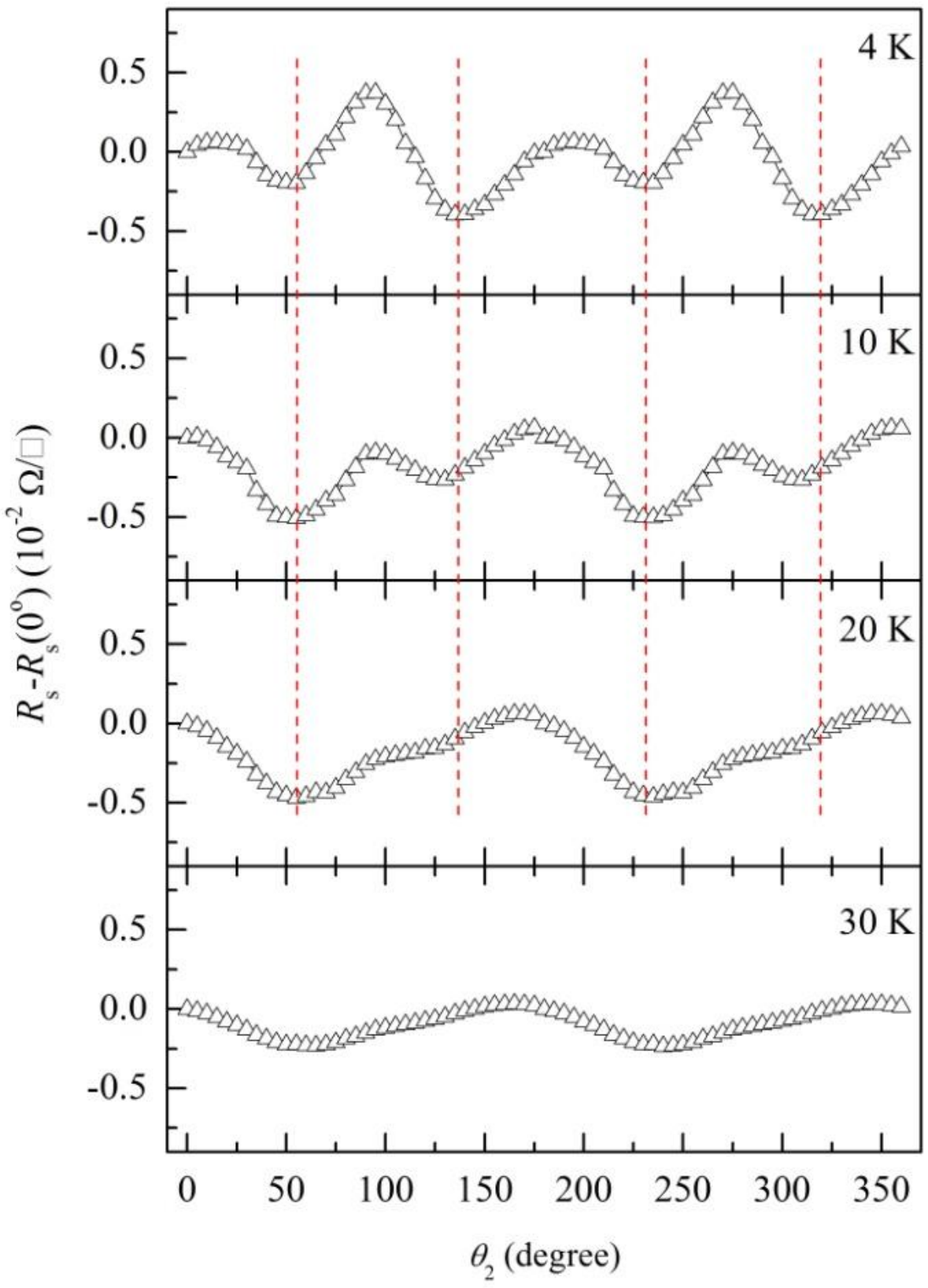

Supplementary Fig. S5 $R_s - R_s(\theta_2 = 0^o)$ as a function of $\theta_2$ under $B = 9$ T at some selective temperatures for S111.